\documentclass[12pt,letterpaper]{article}

\usepackage[english]{babel}
\usepackage[T1]{fontenc}
\usepackage[utf8]{inputenc}

\usepackage[
    letterpaper,
    margin=1in
]{geometry}

\usepackage{amsmath}
\usepackage{amssymb}
\usepackage{amsfonts}
\usepackage{amsthm}
\usepackage{bbm}
\usepackage{fixmath}
\usepackage[authoryear,round]{natbib}

\usepackage{graphicx}
\usepackage{booktabs}
\usepackage{multirow}
\usepackage{diagbox}
\usepackage{subcaption}

\usepackage{algorithm}
\usepackage{algorithmic}

\usepackage{enumitem}

\newlist{steps}{enumerate}{1}
\setlist[steps]{
    label=\textit{Step \arabic*:},
    leftmargin=*
}

\usepackage{tikz}

\usepackage{comment}

\usepackage[authoryear,round]{natbib}

\usepackage[
    hidelinks
]{hyperref}

\newif\ifblind
\blindfalse
\newcommand{\spacingset}[1]{%
    \renewcommand{\baselinestretch}{#1}%
    \small\normalsize
}

\AtBeginDocument{\spacingset{1.45}}

\theoremstyle{plain}
\newtheorem{assumption}{Assumption}
\newtheorem{condition}{Condition}
\newtheorem{theorem}{Theorem}
\newtheorem{corollary}{Corollary}
\newtheorem{lemma}{Lemma}
\newtheorem{proposition}{Proposition}

\theoremstyle{definition}
\newtheorem{definition}{Definition}
\newtheorem{example}{Example}

\theoremstyle{remark}
\newtheorem{remark}{Remark}

\newenvironment{ass}{\begin{assumption}}{\end{assumption}}
\newenvironment{con}{\begin{condition}}{\end{condition}}

\newenvironment{thm}{\begin{theorem}}{\end{theorem}}
\newenvironment{cor}{\begin{corollary}}{\end{corollary}}

\newenvironment{prop}{\begin{proposition}}{\end{proposition}}

\newtheorem*{theorem*}{Theorem}

\newcommand{\commnt}[1]{}

\title{Conformal Prediction of Complier Individual Treatment Effects with Survival Data}

\newif\ifblind
\blindfalse

\ifblind
    \author{}
\else
    \author{
        Yuxiang Wu and Limin Peng, \thanks{Corresponding author: Limin Peng \texttt{lpeng@emory.edu}.}\\
        \small 
        Department of Biostatistics and Bioinformatics, Emory University\\
        \small
        Atlanta, GA 30030
     }
     \fi

\date{}

\begin{document}

\maketitle

\begin{abstract}
Predicting individual treatment effects (ITEs) is important for personalized decision-making but challenging because only one potential outcome is observed per individual. Much existing work focuses on conditional average treatment effects, which do not provide individual-specific predictions. Conformal prediction yields individual-specific prediction intervals with explicit coverage guarantees, but existing causal conformal methods typically assume no unmeasured confounding, and few address censored survival outcomes. In this work, we propose what is, to our knowledge, the first instrumental variable (IV) conformal inference framework that targets ITEs in the latent complier population, a subpopulation of substantive interest when assessing treatment efficacy, without invoking the no-unmeasured-confounding assumption. Targeting the complier ITE involves concept shift, a change in the conditional outcome distribution, beyond the covariate shift of standard conformal causal inference. We address this with a novel complier-targeted bootstrap resampling procedure together with adjustments for right censoring. We also develop a dedicated ITE sampling procedure, which accommodates censoring in both counterfactual outcomes, to construct prediction intervals for complier ITEs. We establish theoretical coverage guarantees and asymptotic properties, including double robustness. Simulation studies confirm our theoretical findings. An application to a bone marrow transplant dataset demonstrates the utility of the proposed method.
\end{abstract}


\section{Introduction}\label{intro}

Predicting individual treatment effects (ITEs) can provide crucial insights for  personalized medicine and clinical decision-making. Rather than asking whether a treatment is beneficial on average, the goal is to characterize how much a particular patient may benefit from one treatment relative to another. This is fundamentally challenging because, under the potential outcomes framework, only one of the potential outcomes is observed for each individual. Consequently, the individual treatment effect itself is never directly observed.

A large literature has therefore focused on estimating the conditional average treatment effect (CATE), which summarizes the average treatment effect among individuals sharing the same covariate profile. Although CATE is useful for characterizing treatment effect heterogeneity, it does not fully address the problem of predicting an individual treatment effect. In particular, CATE represents a conditional mean contrast and does not quantify the residual uncertainty in an individual's potential outcomes. For individualized decision-making, it is often more informative to provide a range of plausible treatment effects for a given patient together with a transparent guarantee on the uncertainty of that range.

Conformal inference \citep{vovk2005algorithmic} provides an appealing framework for this purpose. It offers model-agnostic predictive inference without requiring restrictive parametric or distributional assumptions and can construct prediction intervals with pre-specified coverage guarantees. In split conformal inference \citep{papadopoulos2002inductive}, the data are divided into training and calibration samples. A working prediction model is fitted to the training data, and non-conformity scores are computed on the calibration data. An appropriate empirical quantile of these scores is then used to construct prediction intervals for new observations. This sample-splitting strategy substantially reduces the computational burden of full conformal inference and readily accommodates flexible prediction algorithms \citep{j2018distribution}. To account for heteroscedasticity, \cite{r2019conformalized} proposed conformalized quantile regression (CQR), which adapts interval widths to local predictive uncertainty. More recently, \cite{l2020conformal} extended conformal prediction to causal inference and developed predictive intervals for potential outcomes and ITEs.

Despite these advances, two important limitations restrict the applicability of existing conformal causal inference methods in biomedical studies. First, most methods rely on the no-unmeasured-confounding assumption, requiring treatment assignment to be conditionally independent of the potential outcomes given observed covariates. This assumption is difficult to justify when important treatment-selection factors are unmeasured. Second, relatively little work has addressed survival outcomes, for which right censoring creates an additional layer of missingness and distributional distortion.

These challenges arise naturally in many biomedical studies, including our motivating study of patients with diffuse large B-cell lymphoma (DLBCL) from the Center for International Blood and Marrow Transplant Research (CIBMTR). A question of critical interest is the individual treatment effect of pre-transplant rituximab on progression-free survival (PFS). Some clinically relevant factors, such as molecular subtype, were not measured but may have influenced treatment choice, raising concerns about the plausibility of the no-unmeasured-confounding assumption \citep{w2019estimation}. In addition, PFS is subject to right censoring due to the end of follow-up.

Utilizing an instrumental variable (IV), when available, provides a useful and principled approach to causal inference in the presence of unmeasured confounding. An IV is typically characterized as being independent of unmeasured confounders
but related to the treatment, and influencing the outcome only through its effect on the
treatment.
Under the standard latent class framework of IV analysis, where the IV and the treatment are both binary, individuals can be classified into latent compliance strata, including compliers, always-takers, never-takers, and defiers. The latent
complier population is  a subpopulation of substantive interest when assessing treatment efficacy, and complier causal treatment effects  can be identified under fewer untestable assumptions than those required for global treatment effect defined over the whole population \citep{a1996identification}. 
Existing IV methods for survival outcomes with binary treatment and IV have tackled complier-specific causal estimands, including the complier causal hazard difference \citep{Baker1994, Nie2011}, complier causal hazard ratio \citep{Li2016,b2021causal}, complier location-shift causal effect \citep{Lin2014,Yu2015}, and complier quantile causal effect \citep{w2019estimation}. However, these estimands are typically formulated conditional on covariates and share a limitation similar to that of CATE: they do not directly address the goal of predicting individual treatment effects.

To fill these gaps, we develop, to our knowledge, the first framework to integrate IV with conformal causal inference under right censoring, thereby enabling predictive inference  within the latent complier population without invoking the conventional no-unmeasured-confounding assumption. A key challenge is that targeting the latent complier population significantly changes the conformal calibration problem: the observed sample and the target population may differ not only in their covariate distributions, but also in their conditional outcome distributions. That is, targeting compliers introduces a concept shift in addition to the usual covariate shift. Additional complications introduced by right censoring are multifold: it creates a discrepancy between the observed and latent survival distributions among compliers, and ITE prediction requires joint handling of two potentially censored counterfactual outcomes.

In our proposals, we address the joint covariate and concept shift through a new complier-targeted bootstrap resampling scheme that reconstructs the target distribution required for valid conformal calibration. To this end,  IV plays an important role  in two distinct ways. First, we employ the IV method proposed by \cite{w2019estimation} to fit a working complier quantile regression model to estimate  conditional lower and upper quantiles based on a training dataset. Second, we exploit the special properties of IV to derive  weights used to account for covariate and concept shifts from the observed data. {To accommodate censoring, we combine inverse probability of censoring weighting (IPCW) with targeted resampling \citep{q2025conformal} to correct the discrepancy between the observed and latent survival distributions among compliers. We further develop a dedicated ITE sampling procedure tailored to contrast between two potential outcomes, both subject to censoring. The resulting framework yields prediction intervals for both potential survival outcomes and ITEs in the complier population. We provide rigorous theoretical justification for the proposed conformal prediction procedure by establishing coverage guarantees for the resulting intervals and characterizing its double-robustness properties. Extensive simulations evaluate finite-sample coverage and interval width under varying degrees of confounding and censoring, providing empirical support for our theoretical findings. We also demonstrate the practical utility of the proposed method through an application to the CIBMTR DLBCL dataset.

The remainder of the paper proceeds as follows. We first introduce potential outcomes set-up, including notation and assumptions, in Section~\ref{notation_assumption}. The proposed procedures for constructing prediction intervals for potential outcomes and ITEs are then presented in Section~\ref{method}, followed by the theoretical investigations in Section~\ref{theory}. 
Simulation studies are reported in Section~\ref{simu}, and an application to CIBMTR DLBCL dataset in Section~\ref{real}. We conclude with a discussion in Section~\ref{discussion}.

\section{Potential Outcome Notation and Assumptions}
\label{notation_assumption}

Consider $n$ i.i.d.\ subjects. Let $T_i$ and $C_i$ denote time-to-event (i.e., survival outcome) and time-to-censoring respectively. Under right censoring, we observe
$\widetilde{T}_i=\min(T_i,C_i)$, $\Delta_i=I(T_i\le C_i)$, 
together with $(V_i,D_i,\mathbf{X}_i)$, where $V_i\in\{0,1\}$ denote a binary IV, $D_i\in\{0,1\}$ the observed treatment, and $\mathbf{X}_i\in\mathbb{R}^p$ a vector of baseline covariates. The observed data are
$
\mathcal{D}
=
\Large\{
\large(
\widetilde{T}_i,\Delta_i,V_i,D_i,\mathbf{X}_i^{T}
\large)^T
\Large\}_{i=1}^{n}$.

Let $\mathcal{I}=\{1,\ldots,n\}$ denote the full index set. Define
$
\mathcal{I}_{d\delta}
=
\{i\in\mathcal{I}:D_i=d,\Delta_i=\delta\}$ and 
$\mathcal{I}_{d}
=
\mathcal{I}_{d0}\cup\mathcal{I}_{d1},
$
for $d,\delta\in\{0,1\}$. We write
$
n_{d\delta}=|\mathcal{I}_{d\delta}|$,
$n_d=|\mathcal{I}_d|$, and
$n=|\mathcal{I}|,
$
Here, $|\cdot|$ denotes the cardinality of a set.

We adopt standard notation for potential outcomes. Specifically, let $D_i(v)$ denote the potential treatment under instrument level $v\in\{0,1\}$, and let $T_i(d)$ denote the potential survival outcome under treatment $d\in\{0,1\}$. We also write $T_i(v,d)$ for the potential survival outcome under joint intervention $(V,D)=(v,d)$.

Following the standard latent class IV framework \citep{a1996identification}, subjects are classified  as never-takers (i.e., $D_i(0)=D_i(1)=0$,) compliers (i.e., $D_i(0)=0$ and $D_i(1)=1$), always-takers (i.e., $D_i(0)=D_i(1)=0$), or defiers (i.e., $D_i(0)=1$ and $D_i(1)=0$). Our target population is the complier stratum,  equivalently defined by $D_i(1)>D_i(0)$.

We impose the following IV and censoring assumptions.

\begin{ass}[Stable Unit Treatment Value Assumption]\label{ass:1}
Potential treatments and outcomes are well defined, with no interference across subjects and no multiple versions of the instrument or treatment.
\end{ass}

\begin{ass}[Conditional Independence of the Instrument]\label{ass:2}
Conditional on baseline covariates $\mathbf{X}$,
\[
\left\{
T(0,0),T(0,1),T(1,0),T(1,1),D(0),D(1)
\right\}
\perp V
\mid
\mathbf{X}.
\]
\end{ass}

\begin{ass}[Exclusion Restriction]\label{ass:3}
The instrument affects the survival outcome only through treatment:
\[
P\{T(0,d)=T(1,d)\mid\mathbf{X}\}=1,
\qquad d=0,1.
\]
Hence, $T(d)=T(0,d)=T(1,d)$.
\end{ass}

\begin{ass}[Instrument Positivity and Relevance]\label{ass:4}
For almost every $\mathbf{X}$,
$
0<P(V=1\mid\mathbf{X})<1$
and
$
P\{D(1)=1\mid\mathbf{X}\}
>
P\{D(0)=1\mid\mathbf{X}\}.
$
\end{ass}

\begin{ass}[Monotonicity]\label{ass:5}
$P\{D(1)\ge D(0)\mid\mathbf{X}\}=1$.
\end{ass}

\begin{ass}[Conditional Independence of Censoring]\label{ass:6}
The censoring time satisfies
\[
C\perp T\mid(V,D,\mathbf{X}),\qquad
C\perp I\{D(1)>D(0)\}\mid(T,D,\mathbf{X}),
\qquad
C\perp V\mid\mathbf{X}.
\]
\end{ass}

\begin{ass}[Bounded Support]\label{ass:7}
For each $d\in\{0,1\}$, there exist $0<\eta_d\le\infty$ and $\zeta>0$ such that
$
T(d)\le \eta_d$, {a.s.} and 
$P(C>\eta_d)\ge \zeta.
$
\end{ass}

Assumptions~\ref{ass:1}--\ref{ass:5} are standard conditions for identification of complier causal effects under a binary IV \citep{a2003semiparametric}. Assumptions~\ref{ass:6}--\ref{ass:7} address the event and censoring time distributions. Assumption~\ref{ass:6} requires the censoring time to be conditionally independent of the event time, compliance status, and the IV. Assumption~\ref{ass:7} imposes bounded support on the potential outcomes and requires the censoring distribution to have positive support beyond that bound, ensuring identification of the survival distribution up to the truncation point. In practice, this condition can be accommodated by truncating survival times at the maximum observed uncensored event time within each treatment group.

\section{Conformal inference procedure}
\label{method}

Our primary objective is to construct prediction intervals for the potential outcomes $T(d)$ and the complier individual treatment effect (cITE), which is
$
T(1)-T(0)$
within the complier population. For a prespecified miscoverage level $\alpha$, we seek intervals $\mathcal{B}_d(\mathbf{X})$ satisfying
\begin{equation}\label{eq:1}
P\left\{
T(d)\in \mathcal{B}_d(\mathbf{X})
\mid
D=1-d,\,
D(1)>D(0)
\right\}
\ge 1-\alpha,
\qquad d=0,1,
\end{equation}
and a complier ITE interval $\mathcal{B}_{\mathrm{cITE}}(\mathbf{X})$ satisfying
\begin{equation}\label{eq:3}
P\left\{
T(1)-T(0)\in \mathcal{B}_{\rm{cITE}}(\mathbf{X})
\mid
D(1)>D(0)
\right\}
\ge 1-\alpha.
\end{equation}
Under this framework,  the target covariate distribution for potential-outcome prediction is
$
P_{\mathbf{X}\mid D=1-d,\,D(1)>D(0)},
$
while that for cITE prediction is
$
P_{\mathbf{X}\mid D(1)>D(0)}.
$

In this section, we develop procedures for constructing the prediction intervals $\mathcal{B}_{d}(\mathbf{X})$ and $\mathcal{B}_{\mathrm{cITE}}(\mathbf{X})$. The main challenges arise from unmeasured confounding, right censoring, and imbalance between treatment groups, which induce both concept and covariate shifts. Our proposals are outlined as follows. In Section \ref{working_model}, utilizing a dataset randomly sampled from original data, we fit  working local (or complier) conditional quantile models. In Section \ref{prediction_interval}, we develop a complier targeted resampling procedure to construct a balanced bootstrap distribution that mimics a fully observed, complier population. To construct a valid predictive interval for a counterfactual state (e.g., predicting the outcome under control for a subject who actually received the treatment), we compute local non-conformity scores by plugging the bootstrap sample into model obtained in Section \ref{working_model} and reweigh them using a covariate density ratio to correct for the distribution shift between treatment strata. This step culminates in Algorithm 1, which yields prediction intervals for individual potential outcomes with theoretical coverage guarantees. {For prediction intervals of the cITE, standard ITE methods are not applicable because each subject's potential outcome, even under the observed treatment, may still be unobserved due to censoring. A Bonferroni correction applied to the marginal intervals of the two potential outcomes would be valid but overly conservative.  We introduce a Monte Carlo resampling scheme (Algorithm 2) that generates counterfactual outcomes in pairs using the fitted working local quantile regression model. These simulated outcomes are truncated at an empirical support limit to prevent censoring-induced bias. Applying these strategies yields distribution-free prediction intervals for the cITE, which are much tighter than Bonferroni-corrected intervals.}

\subsection{Working complier Causal quantile regression model}
\label{working_model}

Our proposed conformal prediction interval for the  cITE builds on the fundamental framework of conformalized quantile regression \citep{r2019conformalized}, while addressing substantial additional challenges arising from the latent complier population and right censoring of survival outcomes. 

Along this line, our first step is to obtain working estimates for complier conditional quantiles of potential survival outcomes. Utilizing resampling datasets randomly drawn from the original data,  $\mathcal{D}^{*}=\Large\{\large(\Tilde{T}_{i}^{*},\Delta_{i}^{*},V_{i}^{*},D_{i}^{*},\mathbold{X}_{i}^{*T}\large)^{T}\Large\}_{i\in \mathcal{I}^{*}}$, we fit the complier causal quantile regression model of the form, 
\begin{equation}\label{eq:4}
    \begin{aligned}
        Q_{H\left(T\left(d\right)\right)}\left(\tau|\mathbold{X},D\left(1\right)>D\left(0\right)\right)=\beta_{d}\left(\tau\right)d+\mathbold{\beta}_{\mathbold{x}}^{T}\left(\tau\right)\mathbold{X},
    \end{aligned}
\end{equation} 
where $Q_{T\left(d\right)}\left(\tau|\mathbold{X},D\left(1\right)>D\left(0\right)\right)=\inf\{t: P\left(T\left(d\right)\leq t|\mathbold{X}, D\left(1\right)>D\left(0\right)\right)\geq \tau\}$, representing complier conditional quantile function of $T\left(d\right)$, $H\left(t\right): \left(0,\infty\right)\rightarrow \mathcal{R}$ is any pre-specified monotone increasing function, and $\beta_{d}\left(\tau\right)$ and $\mathbold{\beta}_{\mathbold{x}}^{T}\left(\tau\right)$ are regression coefficients for treatment $d$ and covariate $\mathbold{X}$ respectively. {Applying the method developed by \cite{w2019estimation} to $\mathcal{D}^{*}$ with $|\mathcal{I}^{*}|=n$}, we obtain regression estimates $\beta^*_{d}\left(\tau\right)$ and $\mathbold{\beta}^*_{\mathbold{x}}\left(\tau\right)$ by solving the following
estimation equation,
\begin{equation*}
    \begin{aligned}
        n^{-1/2}\sum_{i\in \mathcal{I}^{*}} w_{q}\left(\mathbold{W}_{i}^{*}\right)\mathbold{Z}_{i}^{*}\left[N_{i}(H^{-1}\{\mathbold{\beta}\left(\tau\right)^{T}\mathbold{Z}_{i}^{*}\})-\int_{0}^{\tau}I\left(\Tilde{T}_{i}^{*}\geq H^{-1}\{\mathbold{\beta}\left(\tau\right)^{T}\mathbold{Z}_{i}^{*}\}\right)dG\left(u\right)\right]=0,
    \end{aligned}
\end{equation*}
where $\mathbold{W}_{i}^{*}=\left(\Tilde{T}_{i}^{*}, \Delta_{i}^{*}, D_{i}^{*}, \mathbold{X}_{i}^{*T}\right)^{T}$, $\mathbold{Z}_{i}^{*}=\left(D_{i}^{*},\mathbold{X}_{i}^{*T}\right)^{T}$, $\mathbold{\beta}\left(\tau\right)=\left(\beta_{d}\left(\tau\right), \mathbold{\beta}_{\mathbold{x}}(\tau)^{T}\right)^{T}$, $N_{i}\left(t\right)=I\left(\Tilde{T}_{i}^{*}\leq t, \Delta_{i}^{*}=1\right)$, $G\left(t\right)=-\log\left(1-t\right)$ and 
\begin{equation*}
    \begin{aligned}
        w_{q}\left(\mathbold{W}_{i}^{*}\right)=1-\frac{D_{i}^{*}\left(1-P\left(V_{i}^{*}=1|\mathbold{W}_{i}^{*}\right)\right)}{1-P\left(V_{i}^{*}=1|\mathbold{X}_{i}^{*}\right)}-\frac{\left(1-D_{i}^{*}\right)P\left(V_{i}^{*}=1|\mathbold{W}_{i}^{*}\right)}{P\left(V_{i}^{*}=1|\mathbold{X}_{i}^{*}\right)}.
    \end{aligned}
\end{equation*}
More details about the estimation procedure are provided  in Supplementary Material S.7. Then, for a complier with covariate $\mathbold{X}=\mathbold{x}$, the estimated $\tau$-th conditional quantile of $T(d)$ based on data $\mathcal{D}^{*}$ is given by 
$\hat{Q}_{T\left(d\right)}(\tau|\mathbold{x},D\left(1\right)>D\left(0\right);\mathcal{D}^{*})=H^{-1}\Large( \beta^*_{d}\left(\tau\right)d+\mathbold{\beta}_{\mathbold{x}}^{*T}\left(\tau\right)\mathbold{x}\Large)$.

%\subsection{Non-conformity scores from resampled data}
\subsection{Prediction interval for complier counterfactual outcome}
\label{prediction_interval}
To calibrate the conditional prediction interval obtained from the working model, we cannot directly use survival outcomes from a randomly sampled calibration set because their distribution generally differs from the target distribution, which pertains to  the complier population rather than the overall population and to the {counterfactual outcome $T(d)$ rather than the observed survival outcome $T$ among subjects with $D=1-d$.}

%To correct the covariate shift between the observed and counterfactual states, we adapt the weighting framework of \cite{tibshirani2019conformal} and \cite{l2020conformal}.  We exploit the special structure of the IV to facilitate the derivation of the relevant density ratio weights in this procedure. 
%Specifically, we exploit the structure of the IV to estimate the relevant covariate density ratios and use them to reweigh the local non-conformity scores, thereby constructing valid prediction intervals for potential outcomes under a counterfactual treatment state (e.g., predicting the outcome under control for a subject who actually received treatment). This provides the key building block for conformal prediction of the local ITE. To address these challenges, 
%we propose to compute non-conformity scores based on calibration outcomes generated from a targeted bootstrap resampling procedure that transforms the observed treatment-specific dataset $\mathcal{D}_{d}\doteq
%=\Large\{\large(\widetilde{T}_i,\Delta_i,V_i,D_i,\mathbf{X}_i^{T}\large)^T\Large:\ i\in\mathcal{I}_d\}$ into a resampled dataset whose distribution matches that of the complier population. 

To address this challenge, we first develop a complier-targeted resampling procedure that yields a bootstrap distribution approximating a fully observed complier population. 
%We then compute local nonconformity scores from the resampled data while appropriately accounting for censoring of \(T\). 
The complier-target resampling procedure draws the calibration dataset, $\left(T^{*}_{b},\mathbold{X}^{*}_{b}\right)_{b=1}^{B}$, from $\mathcal{D}_{d}$ based on a well-designed resampling weight that reflects the density ratio, 
${dP_{T,\mathbold{X}|D=d, D\left(1\right)>D\left(0\right)}}/$ ${dP_{T,\mathbold{X}|D=d, \Delta=1}}$. Through applying standard probabilistic arguments and leveraging the special structure of the IV, we derive that
\begin{equation}\label{densityratio_1}
    \begin{aligned}
        \frac{dP_{T,\mathbold{X}|D=d, D\left(1\right)>D\left(0\right)}}{dP_{T,\mathbold{X}|D=d, \Delta=1}}&= \frac{dP_{T,\mathbold{X}|D=d, D\left(1\right)>D\left(0\right)}}{dP_{T,\mathbold{X}|D=d, \Delta=1,D\left(1\right)>D\left(0\right)}}\frac{dP_{T,\mathbold{X}|D=d, \Delta=1,D\left(1\right)>D\left(0\right)}}{dP_{T,\mathbold{X}|D=d, \Delta=1}}\\
        &\propto \frac{P(D\left(1\right)>D\left(0\right)|T,\mathbold{X}, D=d, \Delta=1)}{S_{C}\left(T|\mathbold{X},D=d\right)}\equiv w_d^{rs}(T, \mathbold{X})\\
    &=\begin{cases}
        %1-\frac{P\left(V=1|T,\Delta=1,\mathbold{X},D=d\right)}{P\left(V=1|\mathbold{X}\right)}=
        {S_{C}\left(T|\mathbold{X},D=d\right)}^{-1}
        \left\{1-\frac{P\left(V=1|\Tilde{T},\Delta=1,\mathbold{X},D=d\right)}{P\left(V=1|\mathbold{X}\right)}\right\},\  d=0;\\
        %1-\frac{1-P\left(V=1|T,\Delta=1,\mathbold{X},D=d\right)}{1-P\left(V=1|\mathbold{X}\right)}=
        {S_{C}\left(T|\mathbold{X},D=d\right)}^{-1}\left\{1-\frac{1-P\left(V=1|\Tilde{T},\Delta=1,\mathbold{X},D=d\right)}{1-P\left(V=1|\mathbold{X}\right)}\right\},\  d=1.
    \end{cases}
    \end{aligned}
\end{equation}
The justification of this result is provided in Supplementary Material S.1.

The result in \eqref{densityratio_1} sheds a useful insight that  the resampling weights can be obtained from evaluating $S_C\left(T\mid\boldsymbol{X},D=d\right)$, $P\left(V=1\mid \Tilde T,\Delta=1,\boldsymbol{X},D=d\right)$, and $P(V=1\mid\boldsymbol{X}$, which involve only non-counterfactual variables. Various semiparametric and nonparametric approaches are available to tackle these estimands. For example, $P(V=1\mid T,$ $\Delta=1,\boldsymbol{X},D=d)$ and $P\left(V=1\mid\boldsymbol{X}\right)$ may be estimated via logistic regression \citep{m1989generalized} or gradient boosting method \citep{j2001greedy}, while the survival function of censoring time $S_{C}\left(t|\mathbold{X}=\mathbold{x},D=d\right)$ may be estimated by semi-parametric Cox model \citep{c1972regression} or nonparametric boosting method \citep{j2001greedy}. 
The resampling weight for observation $i\in \mathcal{I}_{d}$ is given by
\begin{equation*}
    \begin{aligned}
    \hat{w}^{rs}_{d}\left(\Tilde{T}_{i},\mathbold{X}_{i};\mathcal{D}\right)=\frac{\Delta_{di}\hat{P}\left(D\left(1\right)>D\left(0\right)|\Tilde{T}_{i},\mathbold{X}_{i}, D=d, \Delta=1\right)}{\hat{S}_{C}\left(\Tilde{T}_{i}|\mathbold{X}_{i},D=d\right)}
    \end{aligned}
\end{equation*}
Here and hereafter, we use the superscript $\hat{}$ to differentiate an estimand from its estimator.
Using the calibrated dataset obtained from the weighted resampling, we compute the complier non-conformity score as %the conformal quantile regression (CQR) can be calcuated by 
\begin{equation*}
    \begin{aligned}
        E_{b}=\max\left\{\hat{Q}_{T\left(d\right)}(\tau_{l}|\mathbold{X}_{b}^{*},D\left(1\right)>D\left(0\right); \mathcal{D})-T_{b}^{*}, T_{b}^{*}-\hat{Q}_{T\left(d\right)}(\tau_{u}|\mathbold{X}_{b}^{*},D\left(1\right)>D\left(0\right);\mathcal{D})\right\}, 
    \end{aligned}
\end{equation*}
where $b=1,\cdots,B$ and $\tau_{u}-\tau_{l}=1-\alpha$. 

%That is, we  exploit the structure of the IV to estimate the relevant covariate density ratios and use them to reweigh the complier non-conformity scores, yielding valid prediction intervals for potential outcomes under a counterfactual treatment state (e.g., predicting the outcome under control for a subject who actually received treatment). %This provides the key building block for conformal prediction of the local ITE.
%Specifically, we estimate the density ratio weights based on the following result:
Note that the distribution of $\left(T^{*}_{b},\mathbold{X}^{*}_{b}\right)$ approximates the distribution of  $(T, \mathbold{X})|D=d, D\left(1\right)>D\left(0\right)$, while the target distribution is that of the counterfactual $(T\left(d\right), \mathbold{X})|D=1-d, D\left(1\right)>D\left(0\right)$. 
To correct the covariate shift between the observed and counterfactual states, we adapt the weighting framework of \cite{tibshirani2019conformal} and \cite{l2020conformal}.  This requires evaluating the density ratio $\frac{dP_{T\left(d\right),\mathbold{X}|D=1-d, D\left(1\right)>D\left(0\right)}}{dP_{T,\mathbold{X}|D=d, D\left(1\right)>D\left(0\right)}}$, which can be simplified by the following result, 
\begin{equation*}
    \begin{aligned}
       & \frac{dP_{T\left(d\right),\mathbold{X}|D=1-d, D\left(1\right)>D\left(0\right)}}{dP_{T,\mathbold{X}|D=d, D\left(1\right)>D\left(0\right)}}=\frac{dP_{\mathbold{X}|D=1-d, D\left(1\right)>D\left(0\right)}}{dP_{\mathbold{X}|D=d, D\left(1\right)>D\left(0\right)}}\\
        &\propto\frac{P(D=1-d,D\left(1\right)>D\left(0\right)|\mathbold{X})}{P(D=d,D\left(1\right)>D\left(0\right)|\mathbold{X})}
        =\frac{P(D\left(1\right)>D\left(0\right)|\mathbold{X},D=1-d)\times P\left(D=1-d|\mathbold{X}\right)}{P(D\left(1\right)>D\left(0\right)|\mathbold{X},D=d)\times P\left(D=d|\mathbold{X}\right)}\\
        &\equiv w_{d}\left(\mathbold{X}\right).
    \end{aligned}
\end{equation*}
Utilizing the special IV property, we show that $P\left(D\left(1\right)>D\left(0\right)|\mathbold{X},D\right)=1-\frac{D(1-P\left(V=1|\mathbold{X},D\right))}{1-P\left(V=1|\mathbold{X}\right)}-\frac{\left(1-D\right)P\left(V=1|\mathbold{X},D\right)}{P\left(V=1|\mathbold{X}\right)}$. Thus, we can estimate $w_{d}\left(\mathbold{X}\right)$  in a manner similar to $w_d^{rs}(T, \mathbold{X})$.
%$P\left(D\left(1\right)>D\left(0\right)|T,\mathbold{X}, D=d, \Delta=1\right)$ based on dataset $\mathcal{D}$. 
Denote the estimator of $w_{d}\left(\mathbold{X}\right)$ by $\hat{w}_{d}\left(\mathbold{X};\mathcal{D}\right)$.  For each bootstrap data point, we calculate its weight value  by $W_{b}=\hat{w}_{d}\left(\mathbold{X}_{b}^{*};\mathcal{D}\right)$. 

When a test data point with covariate $\mathbold{x}$ comes from $(T\left(d\right), \mathbold{X})|D=1-d, D\left(1\right)>D\left(0\right)$,  we obtain the covariate-shift adjusted distribution of $E_{b}$ as
\begin{equation*}
    \begin{aligned}
        \sum_{b=1}^{B}\hat{p}_{b}\left(\mathbold{x}\right)\delta_{E_{b}}+\hat{p}_{\infty}\left(\mathbold{x}\right)\delta_{\infty},
    \end{aligned}
\end{equation*}
where $\hat{p}_{b}\left(\mathbold{x}\right)=\frac{W_{b}}{\sum_{b=1}^{B}W_{b}+\hat{w}_{d}\left(\mathbold{x};\mathcal{D}\right)}$, $\hat{p}_{\infty}\left(\mathbold{x}\right)=\frac{\hat{w}_{d}\left(\mathbold{x};\mathcal{D}\right)}{\sum_{b=1}^{B}W_{b}+\hat{w}_{d}\left(\mathbold{x};\mathcal{D}\right)}$, and $\delta_{\mathbold{y}}$ is the Dirac measure at point $\mathbold{y}$. Let $\eta\left(\mathbold{x}\right)$ denote the $\left(1-\alpha\right)$-th quantile of such a distribution. We propose the prediction interval for $T\left(d\right)$ under  treatment $1-d$ given by
\begin{equation*}
    \begin{aligned}
        \hat{\mathcal{B}}_{d}\left(\mathbold{x}\right)=\left[\hat{Q}_{T\left(d\right)}(\tau_{l}|\mathbold{x},D\left(1\right)>D\left(0\right); \mathcal{D})-\eta\left(\mathbold{x}\right),\hat{Q}_{T\left(d\right)}(\tau_{u}|\mathbold{x},D\left(1\right)>D\left(0\right);\mathcal{D})+\eta\left(\mathbold{x}\right)\right].
    \end{aligned}
\end{equation*}

The full procedure to obtain the prediction interval  $\hat{\mathcal{B}}_{d}$ is described in Algorithm \ref{algorithm1}.
\begin{algorithm}[H]
    \begin{algorithmic}
    \STATE Require the following 
    \begin{itemize}
        \item  $\mathcal{D}=\left\{\left(\Tilde{T}_{i}, \Delta_{i}, V_{i}, D_{i}, \mathbold{X}_{i}^{T}\right)^{T}\right\}_{i\in \mathcal{I}}$, $\mathcal{D}_{d}=\left\{\left(\Tilde{T}_{i}, \Delta_{i}, V_{i},D_{i},\mathbold{X}_{i}^{T}\right)^{T}\right\}_{i\in \mathcal{I}_{d}}$ and $ \mathbold{x}$ comes from $\mathcal{D}_{1-d}=\left\{\left(\Tilde{T}_{i}, \Delta_{i}, V_{i}, D_{i}, \mathbold{X}_{i}^{T}\right)^{T}\right\}_{i\in \mathcal{I}_{1-d}}$.
        \item The miscoverage rate $\alpha$, lower $\tau_{l}$ quantile  and upper $\tau_{u}$ quantile , where $\tau_{u}-\tau_{l}=1-\alpha$. The number of bootstrap dataset B.
        \item The model and weight estimation $\hat{Q}_{T\left(d\right)}(\tau|\mathbold{x},D\left(1\right)>D\left(0\right);\mathcal{D})$, $\hat{w}^{rs}_{d}\left(t,\mathbold{x};\mathcal{D}\right)$  and $\hat{w}_{d}\left(\mathbold{x}; \mathcal{D}\right)$
    \end{itemize}
    
    \STATE 1:  Randomly sample data from $\mathcal{D}$ and generate new dataset given by $\mathcal{D}^{*}=\left\{\left(\Tilde{T}_{i}^{*}, \Delta_{i}^{*}, \mathbold{X}_{i}^{*T}\right)^{T}\right\}_{i\in \mathcal{I}^{*}}$ and obtain the quantile estimation $\hat{Q}_{T\left(d\right)}(\tau|\mathbold{x},D\left(1\right)>D\left(0\right);\mathcal{D}^{*})$.
    \\[1ex]
    \FOR{$b=1,\cdots,B$}
        
        \STATE 2: Weighted sample one pair $\left(T^{*}_{b},\mathbold{X}^{*}_{b}\right)$ from $\mathcal{D}_{d}$ based on the $\hat{w}^{rs}_{d}\left(t,\mathbold{x};\mathcal{D}\right)$.

        \STATE 3: Calculate the conformity score \\
        \begin{center}
        \small
 %           \begin{aligned}
                $ E_{b}=\max\left\{\hat{Q}_{T\left(d\right)}(\tau_{l}|\mathbold{X}_{b}^{*},D\left(1\right)>D\left(0\right);\mathcal{D}^{*})-T_{b}^{*}, T_{b}^{*}-\hat{Q}_{T\left(d\right)}(\tau_{u}|\mathbold{X}_{b}^{*},D\left(1\right)>D\left(0\right);\mathcal{D}^{*})\right\};$
%            \end{aligned}
        \end{center}
        \STATE 4: Calculate the weight $W_{b}=\hat{w}_{d}\left(\mathbold{X}_{b}^{*}; \mathcal{D}\right)$
    \ENDFOR
    \STATE 5: Calcuate the standardized weight: $\hat{p}_{b}\left(\mathbold{x}\right)=\frac{W_{b}}{\sum_{b=1}^{B}W_{b}+\hat{w}_{d}\left(\mathbold{x}; \mathcal{D}\right)}$ and $\hat{p}_{\infty}\left(\mathbold{x}\right)=\frac{\hat{w}_{d}\left(\mathbold{x}; \mathcal{D}\right)}{\sum_{b=1}^{B}W_{b}+\hat{w}_{d}\left(\mathbold{x}; \mathcal{D}\right)}$.
    \STATE 6: Obtain $\left(1-\alpha\right)-th$ quantile of the distribution $\sum_{b=1}^{B}\hat{p}_{b}\left(\mathbold{x}\right)\delta_{E_{b}}+\hat{p}_{\infty}\left(\mathbold{x}\right)\delta_{\infty}$ as $\eta\left(\mathbold{x}\right)$.

    \STATE Output: $2\hat{\mathcal{B}}_{d}\left(\mathbold{x}\right)=\left[\hat{Q}_{T\left(d\right)}(\tau_{l}|\mathbold{x},D\left(1\right)>D\left(0\right); \mathcal{D})-\eta\left(\mathbold{x}\right),\hat{Q}_{T\left(d\right)}(\tau_{u}|\mathbold{x},D\left(1\right)>D\left(0\right);\mathcal{D})+\eta\left(\mathbold{x}\right)\right]$
    \end{algorithmic}
\caption{The proposed prediction interval for complier counterfactual  outcome.}\label{algorithm1}
\end{algorithm}

\subsection{From counterfactual to complier individual treatment effect}
\label{weighted_conformal}

When the survival outcome $T$ in a test dataset is fully observed, the prediction interval for the complier individual treatment effect, $\mathcal{B}_{cITE}\left(\mathbold{X}\right)$,  can be directly obtained via the nest method. That is,
\begin{equation*}
    \begin{aligned}
        \mathcal{B}_{cITE}^{\left(1\right)}\left(\mathbold{X}\right)=\begin{cases}
        T-\mathcal{B}_{0}\left(\mathbold{X}\right)=\left[T\left(1\right)-B_{0}^{R}\left(\mathbold{X}\right), T\left(1\right)-B_{0}^{L}\left(\mathbold{X}\right)\right],\ \  D=1, D\left(1\right)>D\left(0\right);\\
        \mathcal{B}_{1}\left(\mathbold{X}\right)-T=\left[B_{1}^{L}\left(\mathbold{X}\right)-T\left(0\right),B_{1}^{R}\left(\mathbold{X}_{i}\right)-T\left(0\right)\right],\ \  D=0, D\left(1\right)>D\left(0\right),\\
        \end{cases}
    \end{aligned}
\end{equation*}
where $B_{d}^{R}(\mathbold{X})$ and $B_{d}^{L}(\mathbold{X})$ are the right and left endpoints of $\mathcal{B}_{d}(\mathbold{X})$ that target $\geq 1-\alpha$ coverage ($d=0, 1$). It is easy to see that
\begin{eqnarray*}
\small
       &&P\left(T\left(1\right)-T\left(0\right)\in \mathcal{B}_{cITE}^{\left(1\right)}\left(\mathbold{X}\right)|D\left(1\right)>D\left(0\right)\right)\\
       &&\hskip 0.2in =P\left(T\left(0\right)\in \mathcal{B}_{0}\left(\mathbold{X}\right)|D=1,D\left(1\right)>D\left(0\right))P(D=1|D\left(1\right)>D\left(0\right)\right)\\ 
       &&\hskip 0.3in +P\left(T\left(1\right)\in \mathcal{B}_{1}\left(\mathbold{X}\right)|D=0,D\left(1\right)>D\left(0\right)\right)P\left(D=0|D\left(1\right)>D\left(0\right)\right). %\geq 1-\alpha.
\end{eqnarray*}
Thus, the at least $1-\alpha$ coverage  results for $\mathcal{B}_{0}\left(\mathbold{X}\right)$ and $\mathcal{B}_{1}\left(\mathbold{X}\right)$ can carry over to $\mathcal{B}_{cITE}^{\left(1\right)}\left(\mathbold{X}\right)$.

However, in practice, the survival outcome $T$ is often subject to censoring and is not observed; thus the nest method is often not appropriate. To preserve sufficient coverage, Bonferroni correction may be applied, leading to a prediction interval taking the form, 
\begin{equation*}
    \begin{aligned}
         \mathcal{B}_{cITE}^{\left(2\right)}\left(\mathbold{X}\right)=\mathcal{B}_{1}\left(\mathbold{X}\right)-\mathcal{B}_{0}\left(\mathbold{X}\right)=\left[B^{L}_{1}\left(\mathbold{X}\right)-B^{R}_{0}\left(\mathbold{X}\right), B^{R}_{1}\left(\mathbold{X}\right)-B^{L}_{0}\left(\mathbold{X}\right)\right],
    \end{aligned}
\end{equation*}
where $B_{d}^{R}(\mathbold{X})$ and $B_{d}^{L}(\mathbold{X})$ are the right and left endpoints of $\mathcal{B}_{d}(\mathbold{X})$ that targets $\geq 1-\alpha/2$ coverage.  Then  $\mathcal{B}_{cITE}^{\left(2\right)}\left(\mathbold{X}\right)$ can be use target $\geq 1-\alpha$ coverage based on the fact that $P\left(T\left(1\right)-T\left(0\right)\notin \mathcal{B}_{cITE}^{\left(2\right)}\left(\mathbold{X}\right)|D\left(1\right)>D\left(0\right)\right)\leq \sum_{d=0}^{1}P(T\left(d\right)\notin \mathcal{B}_{d}\left(\mathbold{X}\right)|D\left(1\right)>D\left(0\right))$.
However, applying such a Bonferroni correction is expected to yield overly conservative results.
%
%One problem is the survival time is censoring and the other one is that the corresponding compiler outcome is unobservable. The other way to construct the predictive interval for the treatment effect is based on the Bonferroni correction. We first construct the predictive interval for $T\left(1\right)$ and $T\left(0\right)$ such that
%\begin{equation*}
%    \begin{aligned}
%        P\left(T\left(d\right)\in \mathcal{B}_{d}\left(\mathbold{X}\right)|D\left(1\right)>D\left(0\right)\right)&\geq 1-\frac{\alpha}{2},\quad\text{for}\quad d=0,1.
%    \end{aligned}
%\end{equation*}
%Then $\mathcal{B}_{LCTE}^{\left(2\right)}\left(\mathbold{X}\right)$ is given by 
%\begin{equation*}
%    \begin{aligned}
%         \mathcal{B}_{LCTE}^{\left(2\right)}\left(\mathbold{X}\right)=\mathcal{B}_{1}\left(\mathbold{X}\right)-\mathcal{B}_{0}\left(\mathbold{X}\right)=\left[B^{L}_{1}\left(\mathbold{X}\right)-B^{R}_{0}\left(\mathbold{X}\right), B^{R}_{1}\left(\mathbold{X}\right)-B^{L}_{0}\left(\mathbold{X}\right)\right]
%    \end{aligned}
%\end{equation*}
%Then the mis-coverage rate is given by
%\begin{equation*}
%    \begin{aligned}
%        P\left(T\left(1\right)-T\left(0\right)\notin \mathcal{B}_{LCTE}^{\left(2\right)}\left(\mathbold{X}\right)|D\left(1\right)>D\left(0\right)\right)&\leq P\left(\bigcup_{d=0}^{1}\{T\left(d\right)\notin \mathcal{B}_{d}\left(\mathbold{X}\right)\}|D\left(1\right)>D\left(0\right)\right)\\
%        &\leq \sum_{d=0}^{1}P(T\left(d\right)\notin \mathcal{B}_{d}\left(\mathbold{X}\right)|D\left(1\right)>D\left(0\right))\leq \alpha.
%    \end{aligned}
%\end{equation*}

 To overcome the problem, we employ the Monte Carlo individual treatment effect sampling \citep{j2025convolution}, and propose to construct the predictive interval for the complier individual treatment effect as in Algorithm \ref{algorithm2}. {The main steps include (i) while sampling $T_{b}^{*}\left(d\right)$ using the procedure described in Section \ref{prediction_interval},  simultaneously bootstrap sample $T_{b}^{*}\left(1-d\right)$ via probability integral transform theorem, namely, 
 $$T_{b}^{*}\left(1-d\right)=\min\left\{\hat{Q}_{T\left(1-d\right)}(U|\mathbold{X}_{b}^{*},D\left(1\right)>D\left(0\right);\mathcal{D}^{*}),\hat{\eta}_{1-d}\right\},\ \   b=1,\cdots,B;$$
(ii) assess the non-conformity score associated with the working prediction interval, 
$$\hat{Q}_{T\left(1\right)}\left(\tau_{l}|\mathbold{X}_{b}^{*},D\left(1\right)>D\left(0\right);\mathcal{D}^{*}\right)-\hat{Q}_{T\left(0\right)}\left(\tau_{u}|\mathbold{X}_{b}^{*},D\left(1\right)>D\left(0\right);\mathcal{D}^{*}\right)\ \ {\rm with}\ \ \tau_u-\tau_l=1-{\alpha\over 2},$$ using the formula for $E_b^{tr}$ in Step 4 of Algorithm 2; (iii) use weighted conformal inference to address the covariate shift between the 
the source distribution, $\left(T_{b}^{*}\left(d\right), T_{b}^{*}\left(1-d\right), \mathbold{X}_{b}^{*}\right)\sim (T\left(d\right),T\left(1-d\right),\mathbold{X}_{b}^{*})|D=d, D\left(1\right)>D\left(0\right)$ under Condition 7, and the target distribution, $(T\left(d\right),T\left(1-d\right),\mathbold{X}_{b}^{*})|$ $D\left(1\right)>D\left(0\right)$. }% {\color{blue}It is under Condition 7, the T(0) and T(1) are independent so the marginal generated distribution is equal to joint distribution.}

To perform the weighted conformal inference in  (iii), the key task is  to estimate the corresponding density ratio weight. To this end, we derive that
\begin{equation*}
    \begin{aligned}
        \frac{dP_{\mathbold{X}|D\left(1\right)>D\left(0\right)}}{dP_{\mathbold{X}|D=d, D\left(1\right)>D\left(0\right)}}
        \propto&
\frac{P(D=d,D\left(1\right)>D\left(0\right)|\mathbold{X})+P(D=1-d,D\left(1\right)>D\left(0\right)|\mathbold{X})}{P\left(D=d,D\left(1\right)>D\left(0\right)|\mathbold{X}\right)}\\
        &=1+\frac{P(D=1-d,D\left(1\right)>D\left(0\right)|\mathbold{X})}{P\left(D=d,D\left(1\right)>D\left(0\right)|\mathbold{X}\right)}\\
        &=1+\frac{P\left(D\left(1\right)>D\left(0\right)|\mathbold{X},D=1-d\right)\times P\left(D=1-d|\mathbold{X}\right)}{P\left(D\left(1\right)>D\left(0\right)|\mathbold{X},D=d\right)\times P\left(D=d|\mathbold{X}\right)}\equiv w_{d}^{tr}\left(\mathbold{X}\right),
    \end{aligned}
\end{equation*}
where $P\left(D\left(1\right)>D\left(0\right)|\mathbold{X},D\right)=1-\frac{D\left(1-P\left(V=1|\mathbold{X},D\right)\right)}{1-P\left(V=1|\mathbold{X}\right)}-\frac{\left(1-D\right)P\left(V=1|\mathbold{X},D\right)}{P\left(V=1|\mathbold{X}\right)}$. Given this result, we can apply the same strategies for estimating $\hat w_d^{rs}$ as discussed in Section \ref{prediction_interval} to obtain an estimator of $w_{d}^{tr}\left(\mathbold{X}\right)$, denoted by $\hat{w}_{d}^{tr}\left(\mathbold{X};\mathcal{D}\right)$. 
The proposed prediction interval for cITE is given by
     \begin{equation*}
        \begin{aligned}
            \hat{\mathcal{B}}_{d,cITE}^{\left(3\right)}\left(\mathbold{x}\right)=&\left[\hat{Q}_{T\left(1\right)}\left(\tau_{l}|\mathbold{x},D\left(1\right)>D\left(0\right); \mathcal{D}\right)-\hat{Q}_{T\left(0\right)}\left(\tau_{u}|\mathbold{x},D\left(1\right)>D\left(0\right);\mathcal{D}\right)-\eta^{tr}\left(\mathbold{x}\right)\right.\\
            &\quad\left.,\hat{Q}_{T\left(1\right)}\left(\tau_{u}|\mathbold{x},D\left(1\right)>D\left(0\right);\mathcal{D}\right)-\hat{Q}_{T\left(0\right)}\left(\tau_{l}|\mathbold{x},D\left(1\right)>D\left(0\right);\mathcal{D}\right)+\eta^{tr}(\mathbold{x})\right],
        \end{aligned}
    \end{equation*}
   where $\eta^{tr}(\mathbold{x})$ is defined in Step 7 of Algorithm \ref{algorithm2}.  The detail procedure is described in Algorithm \ref{algorithm2}.
\begin{algorithm}
\footnotesize
    \begin{algorithmic}
    \STATE Require the following 
    \begin{itemize}
        \item  $\mathcal{D}=\left\{\left(\Tilde{T}_{i}, \Delta_{i}, V_{i}, D_{i}, \mathbold{X}_{i}^{T}\right)^{T}\right\}_{i\in \mathcal{I}}$ and $\mathcal{D}_{d}=\left\{\left(\Tilde{T}_{i}, \Delta_{i}, V_{i},D_{i},\mathbold{X}_{i}^{T}\right)^{T}\right\}_{i\in \mathcal{I}_{d}}$ and $ \mathbold{x}$ comes from the test dataset.
        \item The miscoverage rate $\alpha$, lower $\tau_{l}$ quantile  and upper $\tau_{u}$ quantile , where $\tau_{u}-\tau_{l}=1-\frac{\alpha}{2}$. The number of bootstrap dataset B.
        \item The model and weight estimation $\hat{Q}_{T\left(d\right)}\left(\tau|\mathbold{x},D\left(1\right)>D\left(0\right);\mathcal{D}\right)$, $\hat{w}^{rs}_{d}\left(t,\mathbold{x};\mathcal{D}\right)$  and $\hat{w}_{d}^{tr}\left(\mathbold{x}; \mathcal{D}\right)$.
        \item The $\eta_{1-d}$ that is defined in Assumption 7 is estimated by 
        \begin{equation*}
            \begin{aligned}
                \hat{\eta}_{1-d}=\max_{i\in \mathcal{I}_{1-d},\Delta_{i}=1}\left\{\Tilde{T}_{i}\right\}
            \end{aligned}
        \end{equation*}
    \end{itemize}
    
    \STATE 1:  Randomly sample data from $\mathcal{D}$ and generate new dataset given by $\mathcal{D}^{*}=\left\{\left(\Tilde{T}_{i}^{*}, \Delta_{i}^{*}, \mathbold{X}_{i}^{*T}\right)^{T}\right\}_{i=1}^{n}$ and obtain the quantile estimation $\hat{Q}_{T\left(d\right)}\left(\tau|\mathbold{x},D\left(1\right)>D\left(0\right);\mathcal{D}^{*}\right)$.
    
    \FOR{$b=1,\cdots B$}
        
        \STATE 2: Weighted sample one pair $\left(T^{*}_{b}\left(d\right),\mathbold{X}^{*}_{b}\right)$ from $\mathcal{D}_{d}$ based on the $\hat{w}^{rs}_{d}\left(t,\mathbold{x};\mathcal{D}\right)$.
        
        \STATE 3: Generate $U\sim U\left(0,1\right)$ and $T_{b}^{*}\left(1-d\right)=\min\{\hat{Q}_{T\left(1-d\right)}\left(U|\mathbold{X}_{b}^{*},D\left(1\right)>D\left(0\right);\mathcal{D}^{*}\right),\hat{\eta}_{1-d}\}$
        \STATE 4: Calculate the non-conformity score % {\color{blue} Update the notation in the Theorem 3 and Supplementary Materials S.5 and S.6 }
        \begin{equation*}
        \footnotesize
            \begin{aligned}
                 {E_{b}^{tr}}=\max&\left\{\hat{Q}_{T\left(1\right)}\left(\tau_{l}|\mathbold{X}_{b}^{*},D\left(1\right)>D\left(0\right);\mathcal{D}^{*}\right)-\hat{Q}_{T\left(0\right)}\left(\tau_{u}|\mathbold{X}_{b}^{*},D\left(1\right)>D\left(0\right);\mathcal{D}^{*}\right)-(T_{b}^{*}\left(1\right)-T_{b}^{*}\left(0\right)),\right.\\
                 &\quad\left.T_{b}^{*}\left(1\right)-T_{b}^{*}\left(0\right)-\left(\hat{Q}_{T\left(1\right)}\left(\tau_{u}|\mathbold{X}_{b}^{*},D\left(1\right)>D\left(0\right);\mathcal{D}^{*}\right)-\hat{Q}_{T\left(0\right)}\left(\tau_{l}|\mathbold{X}_{b}^{*},D\left(1\right)>D\left(0\right);\mathcal{D}^{*}\right)\right)\right\};
            \end{aligned}
        \end{equation*}
        \STATE 5: Calculate the weight {$W_{b}^{tr}=\hat{w}_{d}^{tr}\left(\mathbold{X}_{b}^{*}; \mathcal{D}\right)$.}
    \ENDFOR
    
    \STATE 6: Calculate the standardized weight: {$\hat{p}_{b}^{tr}\left(\mathbold{x}\right)=\frac{W_{b}^{tr}}{\sum_{b=1}^{B}W_{b}^{tr}+\hat{w}_{d}^{tr}\left(\mathbold{x}; \mathcal{D}\right)}$ and $\hat{p}_{\infty}^{tr}\left(\mathbold{x}\right)=\frac{\hat{w}_{d}^{tr}\left(\mathbold{x}; \mathcal{D}\right)}{\sum_{b=1}^{B}W_{b}^{tr}+\hat{w}_{d}^{tr}\left(\mathbold{x}; \mathcal{D}\right)}$.}
    \STATE 7: Obtain $\left(1-\alpha\right)-th$ quantile of the distribution {$\sum_{b=1}^{B}\hat{p}_{b}^{tr}\left(\mathbold{x}\right)\delta_{E_{b}^{tr}}+\hat{p}_{\infty}^{tr}\left(\mathbold{x}\right)\delta_{\infty}$ as $\eta^{tr}\left(\mathbold{x}\right)$.}

    \STATE Output: {
    \begin{equation*}
    \footnotesize
        \begin{aligned}
            \hat{\mathcal{B}}_{d,cITE}^{\left(3\right)}\left(\mathbold{x}\right)=&\left[\hat{Q}_{T\left(1\right)}\left(\tau_{l}|\mathbold{x},D\left(1\right)>D\left(0\right); \mathcal{D}\right)-\hat{Q}_{T\left(0\right)}\left(\tau_{u}|\mathbold{x},D\left(1\right)>D\left(0\right);\mathcal{D}\right)-\eta^{tr}\left(\mathbold{x}\right)\right.\\
            &\quad\left.,\hat{Q}_{T\left(1\right)}\left(\tau_{u}|\mathbold{x},D\left(1\right)>D\left(0\right);\mathcal{D}\right)-\hat{Q}_{T\left(0\right)}\left(\tau_{l}|\mathbold{x},D\left(1\right)>D\left(0\right);\mathcal{D}\right)+\eta^{tr}(\mathbold{x})\right].
        \end{aligned}
    \end{equation*}
    }
    \end{algorithmic}
\caption{The proposed prediction interval for complier individual treatment effect}
\label{algorithm2}
\end{algorithm}

\section{Asymptotic studies}
\label{theory}
%In the part, we represent the asymptotic properties for the resample distribution and the significant level coverage guarantee for the proposed prediction interval. 
For $\mathbold{Y}_{1},\cdots,\mathbold{Y}_{n}\stackrel{iid}{\sim} P$ on $\mathcal{Y}$, where $\mathcal{Y}$ denotes the range of $\mathbold{Y}$,  define the corresponding empirical measure $P_{n}$ as
%\begin{equation*}
 %   \begin{aligned}
        $P_{n}=\frac{1}{n}\sum_{i=1}^{n}\delta_{\mathbold{Y}_{i}}$,
 %   \end{aligned}
%\end{equation*}
where $\delta_{\mathbold{y}}$ is the Dirac measure at point $\mathbold{y}$. Then for any real-valued function $f$ on $\mathcal{Y}$, define the expectation and empirical expectation of $f(\mathbold{Y})$ respectively as
%\begin{equation*}
   % \begin{aligned}
       $ E\left[f\left(\mathbold{Y}\right)\right]=\int fdP$ and $\quad E_{n}\left[f\left(\mathbold{Y}\right)\right]=\int fdP_{n}=\frac{1}{n}\sum_{i=1}^{n}f\left(\mathbold{Y}_{i}\right)$.
%    \end{aligned}
%\end{equation*}
%The conditional cumulative distribution function (c.d.f.) of survival time $T$ and covariate $\mathbold{X}$ is denoted by 
%\begin{equation*}
 %   \begin{aligned}
Let    $F\left(t,\mathbold{x}|D=d, D\left(1\right)>D\left(0\right)\right)=P\left(T\leq t, \mathbold{X}\leq \mathbold{x}|D=d, D\left(1\right)>D\left(0\right)\right)$, denoting the conditional cumulative distribution function (c.d.f.) of survival time $T$ and covariate $\mathbold{X}$ in compliers.
%    \end{aligned}
%\end{equation*}
An estimator of $F\left(t,\mathbold{x}|D=d, D\left(1\right)>D\left(0\right)\right)$ is given by
\begin{equation*}
    \begin{aligned}
        \hat{F}\left(t,\mathbold{x}|D=d, D\left(1\right)>D\left(0\right)\right)&=\frac{\sum_{i\in \mathcal{I}_{d}}\hat{w}^{rs}_{d}\left(\Tilde{T}_{i},\mathbold{X}_{i};\mathcal{D}\right)I\left(\Tilde{T}_{i}\leq t,\mathbold{X}_{i}\leq\mathbold{x}\right)}{\sum_{i\in \mathcal{I}_{d}}\hat{w}^{rs}_{d}\left(\Tilde{T}_{i},\mathbold{X}_{i};\mathcal{D}\right)}\\
        &=\frac{E_{n}\left[\hat{w}^{rs}_{d}\left(\Tilde{T},\mathbold{X};\mathcal{D}\right)I\left(\Tilde{T}\leq t,\mathbold{X}\leq\mathbold{x},D=d\right)\right]}{E_{n}\left[\hat{w}^{rs}_{d}\left(\Tilde{T},\mathbold{X};\mathcal{D}\right)I\left(D=d\right)\right]},
    \end{aligned}
\end{equation*}

The regularity conditions are listed as follows.
\begin{con}
As $n \rightarrow \infty$, $\frac{n_{d}}{n}\rightarrow c_{d}\in \left(0,1\right)$ and $\frac{n_{d\delta}}{n}\rightarrow c_{d\delta}\in \left(0,1\right)$, for some constant $c_{d}$ and $c_{d\delta}$, where $d=0,1$ and $\delta=0,1$
\end{con}

\begin{con}
The covariate space for $\mathbold{X}$, denoted by $\mathcal{X}$, is bounded and is not contained in a $\left(p-1\right)-$ dimensional hyperplane
\end{con}

\begin{con}
%The conditional survival function of the censoring time, $S_{C}\left(t|\mathbold{X}=\mathbold{x}, D=d\right)$, can consistently estimated in the sense that 
%The conditional distribution of the censoring time and V would be correctly estimated namely
%\begin{equation*}
 %   \begin{aligned}
    $    \sup_{t\leq\eta_{d},\mathbold{x}\in \mathcal{X}}|\hat{S}_{C}\left(t|\mathbold{X}=\mathbold{x}, D=d;\mathcal{D}_{d}\right)-S_{C}\left(t|\mathbold{X}=\mathbold{x}, D=d\right)|\stackrel{p}{\rightarrow} 0$
  %  \end{aligned}
%\end{equation*}
\end{con}

\begin{con}
%As $n\rightarrow\infty$, the estimation of probability in terms of V and D are uniformly consistent 
The following uniform consistency results hold:
\begin{equation*}
\footnotesize
    \begin{aligned}
        (1)&\sup_{t\leq\eta_{d},\mathbold{x}\in \mathcal{X}}\left|\hat{P}\left(V=1|T=t,\mathbold{X}=\mathbold{x}, D=d, \Delta=1;\mathcal{D}\right)-P\left(V=1|T=t,\mathbold{X}=\mathbold{x}, D=d, \Delta=1\right)\right|\stackrel{p}{\rightarrow}0\\
        (2)&\sup_{\mathbold{x}\in \mathcal{X}}\left|\hat{P}\left(V=1|\mathbold{X}=\mathbold{x}, D=d;\mathcal{D}\right)-P\left(V=1|\mathbold{X}=\mathbold{x}, D=d\right)\right|\stackrel{p}{\rightarrow}0\\
        (3)&\sup_{\mathbold{x}\in \mathcal{X}}\left|\hat{P}\left(V=1|\mathbold{X}=\mathbold{x};\mathcal{D}\right)-P\left(V=1|\mathbold{X}=\mathbold{x}\right)\right|\stackrel{p}{\rightarrow}0\\
        (4)&\sup_{\mathbold{x}\in \mathcal{X}}\left|\hat{P}\left(D=1|\mathbold{X}=\mathbold{x};\mathcal{D}\right)-P\left(D=1|\mathbold{X}=\mathbold{x}\right)\right|\stackrel{p}{\rightarrow}0
    \end{aligned}
\end{equation*}
\end{con}

\begin{con}
(1) $\tau_{u}-\tau_{l}=1-\alpha$. {(2) There exists constant $r, b_{1} ,b_{2}>0$, such that $dP\left(T(d)=t(d)|\mathbold{X}=\mathbold{x},D\left(1\right)>D\left(0\right)\right)\in \left[b_{1},b_{2}\right]$ uniformly over all $\left(\mathbold{x},t\left(d\right)\right)$ with 
\begin{equation*}
    \begin{aligned}
        t\left(d\right)&\in \left[Q_{T\left(d\right)}\left(\tau_{l}|\mathbold{X}=\mathbold{x},D\left(1\right)>D\left(0\right)\right)-r,Q_{T\left(d\right)}(\tau_{l}|\mathbold{X}=\mathbold{x},D\left(1\right)>D\left(0\right))+r\right]\\
        &\cup \left[Q_{T\left(d\right)}(\tau_{u}|\mathbold{X}=\mathbold{x},D\left(1\right)>D\left(0\right))-r,Q_{T\left(d\right)}(\tau_{u}|\mathbold{X}=\mathbold{x},D\left(1\right)>D\left(0\right))+r\right].
    \end{aligned}
\end{equation*}
} %{\color{blue} Yes it is correct}
(3) There exists $b_{3}>0$, such that
\begin{equation*}
    \begin{aligned}
        \lim_{n\rightarrow\infty}\sup E\left[\hat{w}_{d}\left(\mathbold{X};\mathcal{D}\right)^{1+b_{3}}\right]<\infty, \lim_{n\rightarrow\infty}E\left[\hat{w}_{d}\left(\mathbold{X};\mathcal{D}\right)Q_{n}\left(\mathbold{X};\mathcal{D}\right)\right]=\lim_{n\rightarrow\infty}E\left[w_{d}\left(\mathbold{X};\mathcal{D}\right)Q_{n}\left(\mathbold{X};\mathcal{D}\right)\right]=0,
    \end{aligned}
\end{equation*}
where 
\begin{equation*}
    \begin{aligned}
        Q_{n}\left(\mathbold{X};\mathcal{D}\right)=\max&\left\{\left|\hat{Q}_{T\left(d\right)}\left(\tau_{l}|\mathbold{X}=\mathbold{x},D\left(1\right)>D\left(0\right),\mathcal{D}\right)-Q_{T\left(d\right)}(\tau_{l}|\mathbold{X}=\mathbold{x},D\left(1\right)>D\left(0\right))\right|,\right.\\
        &\quad\left.\left|\hat{Q}_{T\left(d\right)}\left(\tau_{u}|\mathbold{X}=\mathbold{x},D\left(1\right)>D\left(0\right),\mathcal{D}\right)-Q_{T\left(d\right)}(\tau_{u}|\mathbold{X}=\mathbold{x},D\left(1\right)>D\left(0\right))\right|\right\}
    \end{aligned}
\end{equation*}
\end{con}

\begin{con}
% the estimation of $Q_{T\left(d\right)}(\tau|\mathbold{X},D\left(1\right)>D\left(0\right))$ is uniformly consistent namely
%\begin{equation*}
   % \begin{aligned}
       %As $n\rightarrow\infty$, 
       $ 
       \sup_{\tau\in \left(0,1\right),\mathbold{x}\in\mathcal{X}}\left|\hat{Q}_{T\left(d\right)}\left(\tau|\mathbold{X}=\mathbold{x},D\left(1\right)>D\left(0\right)\right)-{Q}_{T\left(d\right)}\left(\tau|\mathbold{X}=\mathbold{x},D\left(1\right)>D\left(0\right),\mathcal{D}\right)\right|\stackrel{p}{\rightarrow} 0.
       $
%    \end{aligned}
%\end{equation*}
\end{con}

\begin{con}
The relationship between the joint and marginal distribution of T(d) should satisfy: $dP_{T\left(0\right),T\left(1\right)|\mathbold{X},D\left(1\right)>D\left(0\right)}=dP_{T\left(0\right)|\mathbold{X}, D\left(1\right)>D\left(0\right)}dP_{T\left(1\right)|\mathbold{X}, D\left(1\right)>D\left(0\right)}$
\end{con}

{Condition 1 implies a positive probability of an individual belonging to  each treatment group and having an uncensored survival outcome. 
Condition 2 requires covariates to be bounded and satisfy a  nonsingularity condition. Conditions 3 and 4 are needed to ensure accurate weight estimates, $\hat w_d^{rs}$,  $\hat w_d$, and $\hat w_{d}^{tr}$.  
Condition 5 concerns the consistency of working quantile regression model and restrictions on the tail distribution of the potential outcome. Specifically, Condition 5(2) requires the distribution of $T(d)$ have sufficiently light tails, which helps tighten the bound on the coverage probability. Condition 5(3) is an assumption regarding consistency of the working quantile regression.  
Conditions 6 and 7 facilitate the theoretical justification for the cITE prediction interval $\hat{\mathcal{B}}_{d}\left(\mathbold{x}\right)$. 
Condition 6 assumes consistency of the working quantile regression estimator, ensuring that $T_b^*(1-d)$ in Algorithm \ref{algorithm2}  is generately from an asymptotically correct distribution. Condition 7 assumes conditional independence between the potential outcomes \(T(1)\) and \(T(0)\), given \(\boldsymbol{X}\) and \(D(1)>D(0)\), allowing inference on the conditional distribution of \(T(1)-T(0)\) based on the corresponding conditional marginal distributions of \(T(1)\) and \(T(0)\), without further assumptions on their dependence structure. } %{\color{blue}correct Condition 5(4) to Condition 5(3)}
%  guarantees that as sample size of goes infinity, the sample size in the treatment group $d$ and corresponding uncensored subjected would go infinity in the mean time. 
%Condition 4 and 5 are double robust condition of the coverage rate guarantee and guarantee consistency for weight $w_{d}$ and working quantile model at $\tau_{l}$ and $\tau_{u}$. Combining Condition 3 and 4(1)(3), the consistency of re-sampling weight is hold. Condition 4(2)(3) and (4) are sufficient to imply the consistency of $\hat{w}_{d}\left(\mathbold{X}\right)$ and  $\hat{w}_{d}^{tr}\left(\mathbold{X}\right)$. 
%, then the error term of coverage probability can be constrain as small as possible. 

We first establishes uniform consistency of the resampling distribution.
\begin{prop}\label{prop:1}
Under Assumptions 1-7 and Conditions 1-3, 4(1), and 4(3), we have $\hat{F}\left(t,\mathbold{x}|D=d,  D\left(1\right)>D\left(0\right)\right)$ converge to $F\left(t,\mathbold{x}|D=d,  D\left(1\right)>D\left(0\right)\right)$ uniformly, namely
\begin{equation*}
    \begin{aligned}
        \sup_{t\leq\eta_{d},\mathbold{x}\in \mathcal{X}}\left|\hat{F}\left(t,\mathbold{x}|D=d, D\left(1\right)>D\left(0\right)\right)-F\left(t,\mathbold{x}|D=d,  D\left(1\right)>D\left(0\right)\right)\right|=o_{p}\left(1\right).
    \end{aligned}
\end{equation*}
\end{prop}

\noindent The proof of Proposition \ref{prop:1} is given in Supplementary Material S.1.

In Theorem \ref{thm:1}, we  provide a non-asymptotic bound on the coverage probability of the potential outcome prediction interval and identifies three sources of error in $\epsilon_{n,B}(d)$. The first component measures the discrepancy between quantile estimates based on the original dataset $\mathcal{D}$ and the resampled dataset $\mathcal{D}^{*}$. This component converges to zero as the sample size increases, without additional assumptions. The second component captures error in estimating the weights and converges to zero under Conditions 4(2)--(4). The third component captures error from the resampling procedure and converges to zero under Condition 3 and Conditions 4(1) and 4(3).

\begin{thm}\label{thm:1}
Assume that  $E_{\mathbold{X}}\left[w_{d}\left(\mathbold{X}\right)|D=d,\right.$ $\left.D\left(1\right)>D\left(0\right)\right]<\infty$ and $E_{\mathbold{X}}\left[\hat{w}_{d}\left(\mathbold{X};\mathcal{D}\right)|D=d,\right.$ $\left. D\left(1\right)>D\left(0\right),\mathcal{D}\right]<\infty$.
%Let n and B are the sample size of data and number of bootstrap. 
%The prediction interval $\hat{\mathcal{B}}_{d}\left(\mathbold{X}\right)$ is obtained from the Algorithm 1. 
Under Assumptions 1-7 and Conditions 1-2, 
we have
\begin{equation*}
    \begin{aligned}
        &P\left(T\left(d\right)\in \hat{\mathcal{B}}_{d}\left(\mathbold{X}\right)|D=1-d, D\left(1\right)>D\left(0\right)\right)\geq 1-\alpha-\epsilon_{n,B}\left(d\right),\ \ d=0, 1,
    \end{aligned}
\end{equation*}
where 
\begin{equation*}
    \begin{aligned}
        \epsilon_{n,B}&=P\left(Q_{n}\left(\mathbold{X};\mathcal{D},\mathcal{D}^{*}\right)\geq \min\left\{\left|E_{b}-E_{b'}\right|,b,b'=1,\cdots,B\right\}|D=1-d, D\left(1\right)>D\left(0\right)\right)\\
         &+\frac{1}{2}E_{\mathbold{X}}\left[\left|w_{d}\left(\mathbold{X}\right)-\hat{w}_{d}\left(\mathbold{X};\mathcal{D}\right)\right||D=d, D\left(1\right)>D\left(0\right)\right]\\
         &+\frac{1}{2}\int\left|\hat{w}_{d}\left(\mathbold{x};\mathcal{D}\right)\left(dF\left(t,\mathbold{x}|D=d, D\left(1\right)>D\left(0\right)\right)-d\hat{F}\left(t,\mathbold{x}|D=d, D\left(1\right)>D\left(0\right)\right)\right)\right|,
    \end{aligned}
\end{equation*}
with %and the $Q_{n}\left(\mathbold{X};\mathcal{D},\mathcal{D}^{*}\right)$ is defined as
\begin{equation*}
    \begin{aligned}
        Q_{n}\left(\mathbold{X};\mathcal{D},\mathcal{D}^{*}\right)=\max&\left\{\left|\hat{Q}_{T\left(d\right)}\left(\tau_{l}|\mathbold{X}=\mathbold{x},D\left(1\right)>D\left(0\right),\mathcal{D}\right)-\hat{Q}_{T\left(d\right)}\left(\tau_{l}|\mathbold{X}=\mathbold{x},D\left(1\right)>D\left(0\right),\mathcal{D}^{*}\right)\right|,\right.\\
        &\quad\left.\left|\hat{Q}_{T\left(d\right)}\left(\tau_{u}|\mathbold{X}=\mathbold{x},D\left(1\right)>D\left(0\right),\mathcal{D}\right)-\hat{Q}_{T\left(d\right)}\left(\tau_{u}|\mathbold{X}=\mathbold{x},D\left(1\right)>D\left(0\right),\mathcal{D}^{*}\right)\right|\right\}.
    \end{aligned}
\end{equation*}
\end{thm}

\noindent The proof of Theorem \ref{thm:1} is given in Supplementary Material S.2.

Theorem \ref{thm:2} provides non-asymptotic bounds on unconditional and conditional coverage probabilities in terms of the accuracy of the working quantile regression estimator. The error terms $\epsilon_{n,B,C_1}$ and $\epsilon_{n,B,C_2}$ each contain four components. The first two capture the effects of the bootstrap sample size and error in the resampling distribution, respectively. The remaining two quantify error in estimating the quantile model. 

\begin{thm}\label{thm:2} 
Under Assumptions 1-7 and Conditions 1-2 and 5(1)(2),  %{Not need to condition in terms of consistancy},
%In the setting of Proposition \ref{prop:1} and Theorem \ref{thm:1}, assume Condition 5 hold further, then 
there exist a constant $C_{1}$ that only depends on r, $b_{1}$, $b_{2}$, $b_{3}$, $b_{w_{d},1}$, $b_{w_{d},2}$ and M such that 
\begin{equation*}
    \begin{aligned}
        &P\left(T\left(d\right)\in \hat{\mathcal{B}}_{d}\left(\mathbold{X}\right)|D=1-d, D\left(1\right)>D\left(0\right)\right)\geq 1-\alpha-\epsilon_{n,B,C_{1}}\left(d\right),
    \end{aligned}
\end{equation*}
where 
\begin{equation*}
    \begin{aligned}
        \epsilon_{n,B,C_{1}}&=C_{1}\left\{\frac{\left(\log\left(B\right)\right)^{\frac{1+b_{3}\wedge 1}{2(2+b_{3}\wedge 1)}}}{B^{\frac{b_{3}\wedge 1}{2+b_{3}\wedge 1}}}+\left|E\left[\hat{w}_{d}\left(\mathbold{X}_{1}^{*};\mathcal{D}\right)Q_{n}\left(\mathbold{X}_{1}^{*};\mathcal{D}\right)\right]-E\left[\hat{w}_{d}\left(\mathbold{X};\mathcal{D}\right)Q_{n}\left(\mathbold{X};\mathcal{D}\right)\right]\right|^{\frac{1}{3}}\right.\\
        &\quad\quad\quad\left.+(E[\hat{w}_{d}\left(\mathbold{X};\mathcal{D}\right)Q_{n}\left(\mathbold{X};\mathcal{D}\right)])^{\frac{1}{3}}+(E[w_{d}\left(\mathbold{X}\right)Q_{n}\left(\mathbold{X};\mathcal{D}\right)])^{\frac{1}{2}}\right\}
    \end{aligned}
\end{equation*}
Furthermore, for any $\beta\in \left(0,1\right)$, there exits $C_{2}$ that only depends on $r$, $b_{1}$, $b_{2}$, $b_{3}$, $b_{w_{d},1}$, $b_{w_{d},2}$ and M such that, %with probability at least $1-\beta$ 
\begin{equation*}
    \begin{aligned}
        &P_{\mathbold{X}}\left\{P\left(T\left(d\right)\in \hat{\mathcal{B}}_{d}\left(\mathbold{X}\right)|\mathbold{X}, D=1-d, D\left(1\right)>D\left(0\right)\right)\geq 1-\alpha-\epsilon_{n,B,C_{2}}\left(d\right)\right\}\geq 1-\beta,
    \end{aligned}
\end{equation*}
where 
\begin{equation*}
    \begin{aligned}
        \epsilon_{n,B,C_{2}}\left(d\right)&=C_{2}\left\{\frac{\left(\log\left(B\right)\right)^{\frac{1+b_{3}\wedge 1}{2\left(2+b_{3}\wedge 1\right)}}}{B^{\frac{b_{3}\wedge 1}{2+b_{3}\wedge 1}}}+\left|E\left[\hat{w}_{d}\left(\mathbold{X}_{1}^{*};\mathcal{D}\right)Q_{n}\left(\mathbold{X}_{1}^{*};\mathcal{D}\right)\right]-E\left[\hat{w}_{d}(\mathbold{X};\mathcal{D})Q(\mathbold{X};\mathcal{D})\right]\right|^{\frac{1}{3}}\right.\\
        &\quad\quad\quad\left.+(E\left[\hat{w}_{d}\left(\mathbold{X};\mathcal{D}\right)Q_{n}\left(\mathbold{X};\mathcal{D}\right)\right])^{\frac{1}{3}}+\frac{E\left[w_{d}\left(\mathbold{X}\right)Q_{n}\left(\mathbold{X};\mathcal{D}\right)\right]}{\beta}\right\}
    \end{aligned}
\end{equation*}
with  constants $b_{w_{d},1}$, $b_{w_{d},2}$, and $M$ defined in the proof  in Supplementary Material S.3.
\end{thm}

Corollary 1 establishes the asymptotic coverage guarantees corresponding to Theorems 1 and 2. That the coverage of  $\hat{\mathcal{B}}_{d}\left(\mathbold{X}\right)$ requires only one of  Conditions 4 and 5  reflects a doubly robust property of our proposed procedure. 
\begin{cor}\label{cor:1}
{Under Assumptions 1-7 and Conditions 1-3 and 4(1)(3), if either Condition 4(2)(4) or 5 holds}, %{\color{blue} correct the conditions}, 
then  
 \begin{equation*}
    \begin{aligned}
        \lim_{n,B\rightarrow \infty}P\left(T\left(d\right)\in \hat{\mathcal{B}}_{d}\left(\mathbold{X}\right)|D=1-d, D\left(1\right)>D\left(0\right)\right)&\geq 1-\alpha,\quad\text{for}\quad d=0,1.
    \end{aligned}
\end{equation*}
Furthermore, if Condition 5 holds, then for any $\epsilon>0$,
\begin{equation*}
    \begin{aligned}
        \lim_{n,B\rightarrow \infty}P_{\mathbold{X}}\left\{P\left(T\left(d\right)\in \hat{\mathcal{B}}_{d}\left(\mathbold{X}\right)|\mathbold{X},D=1-d, D\left(1\right)>D\left(0\right)\right)\leq 1-\alpha-\epsilon\right\}=0,\quad\text{for}\quad d=0,1.
    \end{aligned}
\end{equation*}
\end{cor}

\noindent The proof of Corollary \ref{cor:1} is given in Supplementary Material S.4.

Finally, Theorem \ref{thm:3} and Corollary \ref{cor:2} establish non-asymptotic and asymptotic coverage guarantees, respectively, for the cITE prediction interval $\hat{\mathcal{B}}_{d, cITE}^{\left(3\right)}\left(\mathbold{X}\right)$.
\begin{thm}\label{thm:3}
 Assume that $E_{\mathbold{X}}\left[w_{d}^{tr}\left(\mathbold{X}\right)|D=d, D\left(1\right)>D\left(0\right)\right]<\infty$ and $E_{\mathbold{X}}[\hat{w}_{d}^{tr}\left(\mathbold{X};\mathcal{D}\right)|D=d, D\left(1\right)>D\left(0\right),\mathcal{D}]<\infty$. 
Under Assumptions 1-7 and Conditions 1, 2, and 7, we have
\begin{equation*}
    \begin{aligned}
        &P\left(T\left(1\right)-T\left(0\right)\in \hat{\mathcal{B}}_{d, cITE}^{\left(3\right)}\left(\mathbold{X}\right)|  D\left(1\right)>D\left(0\right)\right)\geq 1-\alpha-\epsilon_{n,B}^{tr}\left(d\right),
    \end{aligned}
\end{equation*}
where 
{
\begin{equation*}
\footnotesize
    \begin{aligned}
        \epsilon_{n,B}^{tr}\left(d\right)&=P\left(Q_{n}^{tr}\left(\mathbold{X};\mathcal{D},\mathcal{D}^{*}\right)\geq \min\left\{\left|E_{b}^{tr}-E_{b'}^{tr}\right|,b,b'=1,\cdots,B\right\}| D\left(1\right)>D\left(0\right)\right)\\
         &+\frac{1}{2}E_{\mathbold{X}}\left[\left|w_{d}^{tr}\left(\mathbold{X}\right)-\hat{w}_{d}^{tr}\left(\mathbold{X};\mathcal{D}\right)\right||D=d,  D\left(1\right)>D\left(0\right)\right]\\
        &+\frac{1}{2}\int\left|\hat{w}_{d}^{tr}\left(\mathbold{x};\mathcal{D}\right)\left(dF\left(t,\mathbold{x}|D=d,  D\left(1\right)>D\left(0\right))dF\left(t|\mathbold{X}=\mathbold{x}, D=1-d, D\left(1\right)>D\left(0\right)\right)-\right.\right.\right.\\
        &\quad\quad\quad\quad\quad\quad\quad\quad\left.\left. d\hat{F}\left(t,\mathbold{x}|D=d,  D\left(1\right)>D\left(0\right)\right)d\hat{Q}^{-1}_{T\left(1-d\right)}\left(t\wedge\eta_{1-d}|\mathbold{X}=\mathbold{x}, D\left(1\right)>D\left(0\right)\right)\right)\right|,
    \end{aligned}
\end{equation*}}
with
%$the $Q_{n}^{tr}\left(\mathbold{X};\mathcal{D},\mathcal{D}^{*}\right)$ is defined as
\begin{equation*}
\footnotesize
    \begin{aligned}
       Q_{n}^{tr}\left(\mathbold{X};\mathcal{D},\mathcal{D}^{*}\right)=\max&\left\{\left|\hat{Q}_{T\left(1\right)}\left(\tau_{l}|\mathbold{X}=\mathbold{x},D\left(1\right)>D\left(0\right),\mathcal{D}\right)-\hat{Q}_{T\left(0\right)}\left(\tau_{u}|\mathbold{X}=\mathbold{x},D\left(1\right)>D\left(0\right),\mathcal{D}\right)-\right.\right.\\
        &\quad\left.\left.\left(\hat{Q}_{T\left(1\right)}\left(\tau_{l}|\mathbold{X}=\mathbold{x},D\left(1\right)>D\left(0\right),\mathcal{D}^{*}\right)-\hat{Q}_{T\left(0\right)}\left(\tau_{u}|\mathbold{X}=\mathbold{x},D\left(1\right)>D\left(0\right),\mathcal{D}^{*}\right)\right)\right|,\right.\\
        &\quad\left.\left|\hat{Q}_{T\left(1\right)}\left(\tau_{u}|\mathbold{X}=\mathbold{x},D\left(1\right)>D\left(0\right),\mathcal{D}\right)-\hat{Q}_{T\left(0\right)}\left(\tau_{l}|\mathbold{X}=\mathbold{x},D\left(1\right)>D\left(0\right),\mathcal{D}\right)-\right.\right.\\
        &\quad\left.\left.\left(\hat{Q}_{T\left(1\right)}\left(\tau_{u}|\mathbold{X}=\mathbold{x},D\left(1\right)>D\left(0\right),\mathcal{D}^{*}\right)-\hat{Q}_{T\left(0\right)}\left(\tau_{l}|\mathbold{X}=\mathbold{x},D\left(1\right)>D\left(0\right),\mathcal{D}^{*}\right)\right)\right|\right\}.
    \end{aligned}
\end{equation*}
\end{thm}

\begin{cor}\label{cor:2}
 When Proposition 1 and Theorem 3 hold and Conditions 4 and 6 are satisfied, we have  
 \begin{equation*}
    \begin{aligned}
        \lim_{n,B\rightarrow \infty}P\left(T\left(1\right)-T\left(0\right)\in \hat{\mathcal{B}}_{d, cITE}^{\left(3\right)}\left(\mathbold{X}\right)| D\left(1\right)>D\left(0\right)\right)&\geq 1-\alpha.
    \end{aligned}
\end{equation*}
\end{cor}

\noindent The proof of Theorem \ref{thm:3} and Corollary \ref{cor:2} are provided in Supplementary Materials, S.5 and S.6, respectively.

%The Proposition 1 guarantee the uniform consistency in terms of resampling distribution. Theorem 1 is non-asymptotic result of the coverage rate for potential outcome. From the result, it figure out the error source in $\epsilon_{n,B}$, which mainly comes from three parts. For the first part, it is error that quantify the difference of quantile estimation based on the original dataset $\mathcal{D}$ and re-sampling dataset $\mathcal{D}^{*}$. It would coverage to 0 when the sample size increase without any further assumption. In the second part, the error comes from the weight model estimation and would converge to 0 when Condition 4(2)(3)(4) hold. The third part quantify the error comes from the re-sampling procedure and it would coverge to 0 when Condition 3 and 4(1)(3) hold. Theorem 2 is non-asymptotic result of unconditonal and conditional coverage rate in terms of quantile model estimation accuracy. The error terms $\epsilon_{n,B,C_{1}}$ and $\epsilon_{n,B,C_{2}}$ have four parts. The first and second part quantify effect of boostrap size and re-sampling distribution error. The third and forth quantify the quantile model estimation error. The Corollary 1 is asymptotic result for Theorem 1 and 2. The Theorem 3 and Corollary 2 are non-asymptotic and asymptotic result of the coverage rate for individual treatment effect.

\section{Simulation studies}\label{simu}
We conduct simulation studies by applying the proposed procedures to 100 independently simulated datasets, each of sample size $n$, with the significance level set at $\alpha=0.1$.
%Each dataset contains $n$ samples. 

\subsection{Simulation set-ups}\label{setup}
We first generate the compliance type $G$ from a multinomial distribution,
        $Multinomial(1;p_{c},$ $p_{a},p_{n})$,
where $G\in\{c,a,n\}$ represents compliers, always-takers, and never-takers respectively. 
The instrumental variable is generated from the logistic regression model
\begin{equation*}
    \begin{aligned}
        logit\left(P\left(V=1|\mathbold{X}\right)\right)=f_{V}\left(\mathbold{X}\right),
    \end{aligned}
\end{equation*}
where $\mathbold{X}$ includes two covariates, $X_1\sim N(0,1)$ and $X_2\sim Bernoulli(0.5)$.
The treatment variable $D$ is determined by the compliance membership and $V$ as
        $D=V\times I\left(G=c\right)+I\left(G=a\right)$.
Given the compliance membership, the corresponding potential outcomes are generated as
%\begin{equation*}
%    \begin{aligned}
 $       \log\left(T\left(d\right)\right)=f_{G}\left(d,\mathbold{X}\right)+\epsilon_{G}\left(d\right)f_{\epsilon}\left(d,\mathbold{X}\right)$, $d=0, 1$,
 %       \log\left(T\left(1-d\right)\right)&=f_{G}\left(1-d,\mathbold{X}\right)+\epsilon_{G}\left(1-d\right)f_{\epsilon}\left(1-d,\mathbold{X}\right)
  %  \end{aligned}
%\end{equation*}
where {$\epsilon_{G}\left(d\right) \stackrel{\text{i.i.d.}}{\sim} N\left(0,1\right)$ for $G \in \{c, a, n\}$ and $d=0, 1$ and is independent of $\mathbold{X}$}. %{\color{blue} Yes it is correct} 
The outcome models for the three compliance group are specified as 
\begin{equation*}
    \begin{aligned}
        f_{c}\left(D,\mathbold{X}\right)&=-1+D+X_{1}+X_{2}+h\left(\mathbold{X}\right),\\
        f_{a}\left(D,\mathbold{X}\right)&=-2+2\times D+X_{1}+X_{2}+h\left(\mathbold{X}\right),\\
        f_{n}\left(D,\mathbold{X}\right)&=-1+\frac{1}{2}\times D+X_{1}+X_{2}+h\left(\mathbold{X}\right).
    \end{aligned}
\end{equation*}
The true survival outcome is $T=T(D)$. The censoring time $C$ is generated from either a uniform or an exponential distributions to yield  right censoring rates of $15\%$ and $25\%$, respectively.  
The simulated observed dataset is given by $\mathcal{D}=\left\{\left(\Tilde{T}_{i},\Delta_{i},V_{i},D_{i},\mathbold{X}_{i}^{T}\right)^{T}\right\}_{i\in \mathcal{I}}$.

%Based on this data-generating mechanism,
We consider five scenarios with different combinations of $f_V(\mathbold{X})$, $h(\mathbold{X})$, and $f_\epsilon(D,\mathbold{X})$ as shown in Table \ref{tab:simu_setup}. Scenarios 1--3 use a linear IV model paired with a linear outcome model with homoscedastic errors (Scenario 1), a nonlinear outcome model with homoscedastic errors (Scenario 2), or a linear outcome model with heteroscedastic errors (Scenario 3). Scenarios 4 and 5 use a nonlinear IV model paired with linear and nonlinear outcome models, respectively.

To construct  the proposed prediction intervals of potential outcomes using Algorithm 1, we use the following working quantile regression model in all five scenarios:
\begin{equation*}
    \begin{aligned}
        Q_{\log(T\left(d\right))}\left(\tau|\mathbold{X},D\left(1\right)>D\left(0\right)\right)=\beta_{d}\left(\tau\right)d+\beta_{0\mathbold{x}}\left(\tau\right)+\beta_{1\mathbold{x}}\left(\tau\right)X_{1}+\beta_{2\mathbold{x}}\left(\tau\right)X_{2}.
    \end{aligned}
\end{equation*}
To construct the proposed cITE prediction interval using  Algorithm 2, we adopt the same working quantile regression in Scenarios 1 and 4. In Scenarios 2 and 5, we use the following  working model: % to match the true outcome model:
\begin{equation*}
    \begin{aligned}
        Q_{\log(T\left(d\right))}(\tau|\mathbold{X},D\left(1\right)>D\left(0\right))=\beta_{d}\left(\tau\right)d+\beta_{0\mathbold{x}}\left(\tau\right)+\beta_{1\mathbold{x}}\left(\tau\right)X_{1}+\beta_{2\mathbold{x}}\left(\tau\right)X_{2}+\beta_{3\mathbold{x}}\left(\tau\right)X_{1}X_{2}.
    \end{aligned}
\end{equation*}
In Scenarios 3, we use the following  working model: % to match the true outcome model:
\begin{equation*}
    \begin{aligned}
        Q_{\log(T\left(d\right))}(\tau|\mathbold{X},D\left(1\right)>D\left(0\right))=\beta_{d}\left(\tau\right)d+\beta_{0\mathbold{x}}\left(\tau\right)+\beta_{1\mathbold{x}}\left(\tau\right)X_{1}+\beta_{2\mathbold{x}}\left(\tau\right)X_{2}+\beta_{3\mathbold{x}}(\tau)\Phi(X_{1}).
    \end{aligned}
\end{equation*}

\subsection{Result evaluation}\label{simu_eval}

We evaluate prediction interval performance using an independent test dataset,
\begin{equation*}
    \begin{aligned}
        \mathcal{D}_{test}&=\left\{\left(T_{i}\left(1\right),T_{i}\left(0\right),D_{i}\left(0\right),D_{i}\left(1\right),V_{i},D_{i}, \mathbold{X}_{i}^{T}\right)^{T}\right\}_{i\in \mathcal{I}_{test}},
    \end{aligned}
\end{equation*}
generated under the same data-generating scheme as the observed dataset. {An artificial truncation of $T(d)$ at $\hat{\eta}_{d} = \max_{i \in \mathcal{I}_{d},\, \Delta_{i}=1} \{\Tilde{T}_{i}\}$ ($d=0,1$) is imposed to ensure the validity of Assumption~7. } The potential outcome variables are observable in simulations and provide the ground truth for evaluating the prediction intervals for potential outcomes and cITE.

We assess the proposed intervals through empirical coverage rates, defined as the proportion of test individuals for whom the truncated potential outcome or treatment effect falls within the estimated interval.
%for the potential outcomes $T(1)$ and $T(0)$ and their difference
%the \txtblue{truncated potential outcomes}, $\min\left\{T\left(0\right), \eta_{0}\right\}$ and $\min\left\{T\left(1\right), \eta_{1}\right\}$, and their difference $\min\left\{T\left(1\right), \eta_{1}\right\} - \min\left\{T\left(0\right), \eta_{0}\right\}$, where $\eta_{0}$ and $\eta_{1}$ are defined in Assumption~7 and estimated by $\hat{\eta}_{d} = \max_{i \in \mathcal{I}_{d},\, \Delta_{i}=1} \left\{\Tilde{T}_{i}\right\}$ ($d=0,1$). For each interval, the empirical coverage rate i
%, with $\hat{\eta}_{d}$ in place of $\eta_{d}$. 
We denote the coverage rates for $\hat{\mathcal{B}}_{d}\left(\mathbold{X}\right)$, $\hat{\mathcal{B}}_{\text{cITE}}^{\left(1\right)}\left(\mathbold{X}\right)$, $\hat{\mathcal{B}}_{\text{cITE}}^{\left(2\right)}\left(\mathbold{X}\right)$, and $\hat{\mathcal{B}}_{d, \text{cITE}}^{\left(3\right)}\left(\mathbold{X}\right)$ by $\text{CR}_{d}$, $\text{CR}_{\text{cITE}}^{\left(1\right)}$, $\text{CR}_{\text{cITE}}^{\left(2\right)}$, and $\text{CR}_{d, \text{cITE}}^{\left(3\right)}$, for $d \in \{0, 1\}$.

We also report the average length of the estimated intervals across the 100 replications, compared with the oracle length, defined as the difference between the $1-\frac{\alpha}{2}$ and $\frac{\alpha}{2}$ quantiles of $T\left(d\right)$ and of $T\left(1\right)-T\left(0\right)$. Since the oracle length has no closed-form expression, we approximate it by Monte Carlo simulation, as detailed in Supplementary Material~S.9.

To evaluate conditional coverage, we divide the range of  $\Phi\left(X_{1}\right)$, where $\Phi\left(x\right)$ is the standard normal cumulative distribution function, into 10 equal subintervals, $(\left(j-1\right)/10, j/10]$ for $j=1, \dots, 10$. For each subinterval, we calculate the proportion of test individuals with $\Phi(X_1)$ in that subinterval whose potential outcome or cITE falls within the corresponding estimated prediction interval.
For $\hat{\mathcal{B}}_{d}\left(\mathbold{X}\right)$ and $\hat{\mathcal{B}}_{d, \text{cITE}}^{\left(3\right)}\left(\mathbold{X}\right)$, we denote these proportions by  $\text{COND\_CR}_{d}\left(j\right)$ and $\text{COND\_CR}_{d,\text{cITE}}^{\left(3\right)}\left(j\right)$, respectively, and plot them to obtain the conditional coverage curves. The formulas for all evaluation metrics are provided in Supplementary Material S.8.

\subsection{Simulation results}\label{simu_res}
We report results for $n = 1{,}000$ and $3{,}000$, with $B = 500$ or $1{,}500$ bootstrap replicates and $n_{\text{test}} = |\mathcal{I}_{\text{test}}| = 10{,}000$; censoring times are drawn from a uniform distribution. Unconditional coverage is summarized in Table~\ref{tab:coverage}, and average interval length and conditional coverage in Figures~\ref{fig:length_cond_S3} and~\ref{fig:length_cond_S5}. Additional results for other sample sizes $n$, bootstrap sizes $B$, and censoring settings are provided in Supplementary Material~S.10.

Table~\ref{tab:coverage} reports coverage rates across combinations of estimation methods for the distributions of the binary variables (i.e., $V$ and $D$) and for the censoring time distribution. The binary variable distributions are estimated by logistic regression or boosting, and the censoring distribution by a Cox proportional hazards model or boosting. 

As reflected by the results in Table~\ref{tab:coverage}, the proposed intervals for the potential outcomes may be doubly robust, meaning that consistent estimation of either the weight model or the working model suffices for valid coverage.
%; as shown later in this section, this property does not extend to the treatment effect interval. 
Specifically, estimating the binary variable distributions by boosting attains the target $90\%$ coverage in every scenario, since double-robustness Condition~4 holds when the weight $w_{d}\left(\mathbold{X}\right)$ is consistently estimated, whether its true form is linear or non-linear. Estimating them by logistic regression maintains approximately $90\%$ coverage in Scenarios 1--4: in Scenarios 1--3 the binary variable distributions are generated from a linear logistic model, so double robustness holds through the weight model; in Scenario 4 the weight model may not be consistently estimated by logistic regression, but the working model is correctly specified and consistently estimated, satisfying Condition~5. Scenario 5 serves as a sensitivity analysis for the case in which both Conditions~4 and~5 are violated: with logistic regression for the binary variables, $\hat{\mathcal{B}}_{0}\left(\mathbold{X}\right)$ and $\hat{\mathcal{B}}_{1}\left(\mathbold{X}\right)$ yield minor over-coverage and under-coverage, respectively, as expected when neither condition is met.

For the prediction interval of cITE, %(i.e., $T\left(1\right)-T\left(0\right)$ given $D(1)>D(1)$), 
the Bonferroni-corrected interval $\hat{\mathcal{B}}_{\text{cITE}}^{\left(2\right)}\left(\mathbf{X}\right)$ is overly conservative, with coverage rates well above $90\%$. Unlike the intervals for the potential outcomes, $\hat{\mathcal{B}}_{d,\text{cITE}}^{\left(3\right)}\left(\mathbf{X}\right)$ is not doubly robust: it attains the nominal coverage only when both the weight $w_{d}^{\text{tr}}\left(\mathbold{X}\right)$ and the outcome quantiles are consistently estimated. When both the binary variable distributions and the censoring distribution are estimated by boosting (i.e., (Boosting, Boosting)), the coverage rates are close to the target in all scenarios, particularly when $n=3000$. This is expected in Scenarios 1--5, where the working quantile regression model is correctly specified. When the binary variable distributions are estimated by logistic regression, the results are satisfactory in Scenarios 1--3, where the logistic models are correctly specified, but show slight under- or over-coverages in Scenarios 4--5, where they are misspecified. This reflects the impact of inconsistent weight estimation on the constructed prediction intervals.

Figures~\ref{fig:length_cond_S3} and~\ref{fig:length_cond_S5} display the interval length and conditional coverage of $\hat{\mathcal{B}}_{d}(\mathbf{X})$ and $\hat{\mathcal{B}}_{d,\text{cITE}}^{(3)}(\mathbf{X})$ for Scenarios~1 and~5, respectively. For $\hat{\mathcal{B}}_{d}(\mathbf{X})$, the interval length is comparable across weight estimation methods. In Scenario~1, where both the weight model and the working quantile regression model are correctly specified, the interval attains the target conditional coverage for the potential outcomes, as expected. In Scenario~5, the working model is misspecified even though the weights are consistently estimated by boosting. Here the target conditional coverage is no longer attained, especially at extreme values of $\Phi(X_{1})$. For example, the coverage of the interval for $T(1)$ drops below 80\% as $\Phi(X_{1})$ approaches zero. This illustrates the role of Conditions~4 and~5 in securing conditional coverage. For $\hat{\mathcal{B}}_{d,\text{cITE}}^{(3)}(\mathbf{X})$, the interval length is close to the oracle length, which shows its efficiency advantage over the Bonferroni-corrected interval (results not shown). However, its conditional coverage does not hold uniformly over $(0,1)$: it falls well short of the target at very small values of $\Phi(X_{1})$.

In summary, the simulation results agree with the theory developed in Section \ref{theory}. The intervals for the potential outcomes are doubly robust in marginal coverage, while $\hat{\mathcal{B}}_{d,\text{cITE}}^{(3)}(\mathbf{X})$ attains the target coverage only when both the weights and the outcome quantiles are consistently estimated; in practice, estimating the weights by boosting protects against misspecification of parametric weight models. Conditional coverage, by contrast, depends on correct specification of the working quantile regression model, as required by Conditions~4 and~5, and may fail at extreme covariate values even when marginal coverage is maintained.

\section{Real data analysis for bone morrow transplant dataset}
\label{real}
%\subsection{Data and study population}

Diffuse large B-cell lymphoma (DLBCL) is the most common aggressive non-Hodgkin lymphoma. We apply the proposed method to a dataset from the Center for International Blood and Marrow Transplant Research (CIBMTR) comprising 986 DLBCL patients, aged 18 to 76 years, who underwent autologous haematopoietic stem cell transplantation between 1996 and 2003. Of these, 174 received rituximab during pre-transplant treatment and 812 did not. A primary endpoint is progression-free survival (PFS), defined as the time from transplantation to a composite of progressive lymphoma post-transplant, lymphoma recurrence, and death from any cause. We are interested in investigating  how the use of rituximab affects PFS across individuals and in identifying those likely to benefit. 

%Our objective is to identify individual patients who derive a substantial PFS benefit from rituximab.

We consider four baseline patient characteristics, encoded as the following seven binary variables:
\begin{itemize}[itemsep=0pt, parsep=0pt, topsep=4pt]
    \item \textbf{Age ($X_{1}$):} $1$ if the patient is older than 55 years, $0$ otherwise.
    \item \textbf{Chemotherapy regimens ($X_{2}$):} $1$ if the number of regimens exceeds 2, $0$ otherwise.
    \item \textbf{Disease status ($X_{3}$--$X_{6}$):} four dummy variables, equal to $1$ for primary induction failure (PIF) sensitive or second or later complete remission (CR2+) status ($X_{3}$), relapse (REL) sensitive status ($X_{4}$), PIF or REL resistant status ($X_{5}$), and any other status ($X_{6}$).
    \item \textbf{Karnofsky score ($X_{7}$):} $1$ if the score exceeds $90\%$, $0$ otherwise.
\end{itemize}
Thirty-eight patients had missing values for the number of chemotherapy regimens or the Karnofsky performance score and were excluded, leaving 948 patients, of whom 164 received pre-transplant rituximab. 

Summary statistics for the covariates and the endpoint are reported in Table~\ref{tab:realdata_summary}.
%Summary statistics are reported in Table~\ref{tab:realdata_summary}. 
From this table, we note considerable imbalances  between the rituximab and control groups: patients receiving rituximab tended to be older and to have received more chemotherapy regimens. Treatment selection in this cohort is also likely driven by factors not recorded in the registry, such as the molecular subtype of lymphoma \citep{z2017instrumental}, motivating an IV approach.

%\subsection{Instrument}

To select an appropriate IV, we note that between 1996 and 2003, no major changes occurred in clinical practice or technical protocols for autologous hematopoietic stem cell transplantation apart from the FDA approval of rituximab. The timing of approval therefore affects PFS exclusively through the administration of rituximab and is independent of unmeasured confounders. Moreover, patients could not receive rituximab before its approval, suggesting that the monotonicity assumption holds.  Thus, we take an indicator of whether treatment was initiated after 1997, the year of FDA approval, as the IV $V$ \citep{z2017instrumental, w2019estimation}.

%\subsection{Implementation}

In implementing the proposed method, we set the significance level to $\alpha = 0.1$ and the quantile levels to $\tau_{l} = 0.05$ and $\tau_{u} = 0.95$, and we use $B = 1000$ bootstrap replicates. The conditional probabilities of the instrumental variable and treatment assignment, as well as the censoring distribution, are estimated by boosting. The choice of transformation function requires particular care. The conventional log transformation implies multiplicative covariate effects, and thus the absolute effect of treatment and baseline characteristics on PFS keeps growing as $t$ increases. In practice, however, these effects tend to fade over time. To reflect this, we use
\begin{equation*}
    H(t) =
    \begin{cases}
        \log(t), & t < 1,\\[2pt]
        \tfrac{1}{4}(t+1)^{2} - 1, & t \geq 1.
    \end{cases}
\end{equation*}
This function coincides with the log transformation for $t<1$ but increases more rapidly for $t \geq 1$, with the two pieces joining smoothly at $t=1$. Because $H$ rises more steeply at larger $t$, a given change in a covariate translates into a smaller change in PFS. As a result, the influence of covariates on PFS diminishes over time.
%The transformation function requires particular care. The effects of treatment and baseline characteristics on PFS tend to diminish over time, a decay that a simple log transformation cannot capture. We therefore use
%\begin{equation*}
%    \begin{aligned}
%         H\left(t\right)&= \begin{cases}
%    \log\left(t\right), & t<1,\\
%     \tfrac{1}{4}\left(t+1\right)^{2}-1, & t\geq 1,
%    \end{cases}
%    \end{aligned}
%\end{equation*}
%under which PFS is sensitive to feature values at small $t$, where a small change in a feature induces a large change in PFS, and becomes progressively less sensitive as time increases.

%\subsection{Results}

Figure~\ref{fig:real_potential} presents prediction intervals for the potential time to disease progression or death under standard treatment and rituximab, denoted by $B_0(\mathbold{X})$ and $B_1(\mathbold{X})$), respectively, among compliers (i.e., patients who would take rituximab after FDA approval). 
The intervals are displayed across age and Karnofsky performance score categories for patients with more than two prior chemotherapy regimens and REL or PIF resistant disease status, a stratum in which \citet{w2019estimation}'s analysis of the same dataset suggests a stronger treatment effect.
The results suggest that patients who are both younger and have higher Karnofsky performance scores, indicating better overall functional status, tend to have longer potential PFS under standard treatment. Under rituximab, younger age and higher Karnofsky performance scores each appear to associated with longer potential PFS. Across all age and Karnofsky performance score categories, the prediction intervals for potential PFS under rituximab are shifted upward relative to those under standard treatment.

Figure~\ref{fig:real_cITE} displays the cITE prediction intervals in the same stratum, constructed using the Bonferroni correction, $B_{cITE}^{(2)}(\boldsymbol{X})$, and the proposed method, $B_{0,cITE}^{(3)}(\boldsymbol{X})$ and $B_{1,cITE}^{(3)}(\boldsymbol{X})$. The Bonferroni-corrected intervals are substantially wider, with lengths nearly twice those of the proposed intervals. Among the proposed intervals, $B_{1,cITE}^{(3)}(\boldsymbol{X})$ is wider than $B_{0,cITE}^{(3)}(\boldsymbol{X})$, likely reflecting the smaller sample size in the treated group. Although all proposed intervals include $0$, they are consistently shifted toward positive values. Supplementary Material~S.11 reports the corresponding $70\%$ prediction intervals (see Figure S16). The intervals $B_{0,cITE}^{(3)}(\boldsymbol{X})$ have strictly positive lower bounds for patients who are either older or have lower Karnofsky performance scores. At the prediction coverage rate of 70\%, these results may suggest a potential benefit of rituximab for these relatively frail patient groups.

Counterparts of Figures ~\ref{fig:real_potential} and ~\ref{fig:real_cITE} for other combinations of number of prior chemotherapy, disease status, and nominal coverage level  are provided in Supplementary Material~S.11. They offer additional insights into  potential outcomes and cITE for patients with different  characteristics at different confidence levels.

\section{Discussions}\label{discussion}

In this paper, we propose a conformal inference method for constructing valid prediction intervals for complier potential outcomes and the complier individual treatment effect (cITE) when outcomes are subject to right censoring. Our method uses an instrumental variable, which removes the need for the no-unmeasured-confounding assumption, and handles censoring through complier censored quantile regression and tailored resampling schemes. To our knowledge, this is the first work to establish predictive guarantees for individual causal effects in a latent subpopulation while addressing both unmeasured confounding and right censoring. This work thus helps bridge causal inference and distribution-free predictive inference for time-to-event data, and offers a way to draw theoretically justified, individualized causal conclusions from increasingly complex biomedical data.

Our method focuses on a binary instrument and a binary treatment, a setting that arises frequently in practice. It also assumes conditionally independent  right censoring, which is handled through localized inverse probability of censoring weighting. Extending the method to more complex settings, such as dependent censoring or truncation, by incorporating more advanced survival analysis techniques is an important direction for future research.

\section{Data Availability Statement}
The bone marrow transplant data analyzed in Section \ref{real} were obtained from the Center for International Blood and Marrow Transplant Research (CIBMTR). Researchers may request the data directly from the CIBMTR (https://cibmtr.org).

\ifblind
\else
\section{Acknowledgement}\label{acknowledgement}

Research reported in this publication was supported by the National Institute of Diabetes and Digestive and Kidney  of the National Institutes of Health under grant number R01DK136023. The content is solely the responsibility of the authors and does not necessarily represent the official views of the National Institutes of Health.

The bone marrow transplant dataset analyzied in Section~\ref{real} was collected by the Center for International Blood and Marrow Transplant Research (CIBMTR), which is supported primarily by the Public Health Service U24CA076518 from the National Cancer Institute; the National Heart, Lung, and Blood Institute; the National Institute of Allergy and Infectious Diseases; 75R60222C00011 from the Health Resources and Services Administration; N00014-25-2146 from the Office of Naval Research; NMDP; and the Medical College of Wisconsin.
\fi

\newpage
\bibliographystyle{plainnat}
\bibliography{reference_v2.bib}

\newpage

\begin{table}[H] 
    \begin{center}
    \caption{Simulation set-ups for five simulation scenarios}\label{tab:simu_setup}
    \begin{tabular}{|c|c|c|c|c|c|}
        \toprule
        &Scenario 1&Scenario 2&Scenario 3&Scenario 4&Scenario 5\\
        \midrule
        Sample size ($n,n_{test}$)&\multicolumn{5}{c|}{$n=1000$ or $3000$, $n_{test}=10000$}\\
        \midrule
        Covariates($\mathbold{X}=(X_{1},X_{2})^{T}$) &\multicolumn{5}{c|}{$X_{1}\sim N(0,1), X_{2}\sim Bernoulli(0.5)$}\\
        \midrule
        Compliance prbability &\multicolumn{5}{c|}{$(p_{c},p_{a},p_{n})=(\frac{2}{3},\frac{1}{6},\frac{1}{6})$}\\
        \midrule
        IV model ($f_{V}(\mathbold{X})$) &\multicolumn{3}{c|}{$X_{1}+X_{2}$}&\multicolumn{2}{c|}{$\frac{X_{1}^{2}+X_{2}+X_{1}^{2}X_{2}}{2}\wedge\frac{3}{2}$}\\
        \midrule
        Outcome model ($h(\mathbold{X})$) &0&$X_{1}X_{2}$&0&0&$X_{1}X_{2}$\\
        \midrule
        Error term ($f_{\epsilon}(D,\mathbold{X})$) &1&1&$\Phi(X_{1})$&1&1\\
        \bottomrule
    \end{tabular}\label{tb:1}
    \end{center}
\end{table}

\begin{table}[H] 
    \begin{center}
    \caption{Simulation results for coverage rates under five scenarios, evaluated with bootstrap size $B=\frac{n}{2}$ and a 25\% censoring rate from a uniform distribution.}\label{tab:coverage}
    \scalebox{0.5}{\begin{tabular}{ccccccccccccc}
        \toprule
        \multirow{2}{*}{Scenario 1}&\multicolumn{6}{c}{n=1000, B=500}&\multicolumn{6}{c}{n=3000, B=1500}\\
        \cmidrule{2-13}
            &$CR_{0}$&$CR_{1}$&$CR_{cITE}^{(1)}$&$CR_{cITE}^{(2)}$&$CR_{0,cITE}^{(3)}$&$CR_{1,cITE}^{(3)}$&$CR_{0}$&$CR_{1}$&$CR_{cITE}^{(1)}$&$CR_{cITE}^{(2)}$&$CR_{0,cITE}^{(3)}$&$CR_{1,cITE}^{(3)}$\\
        \midrule
        \textbf{(Logistics, Cox)}&0.905(0.035)&0.898(0.035)&0.902(0.024)&0.966(0.011)&0.912(0.041)&0.917(0.037)&0.904(0.022)&0.899(0.020)&0.902(0.015)&0.966(0.007)&0.903(0.023)&0.909(0.026)\\
        \textbf{(Boosting, Cox)}&0.902(0.037)&0.898(0.038)&0.901(0.026)&0.967(0.010)&0.906(0.045)&0.916(0.079)&0.902(0.021)&0.899(0.024)&0.901(0.015)&0.965(0.007)&0.896(0.021)&0.905(0.024)\\
        \textbf{(Logistics, Boosting)}&0.909(0.034)&0.904(0.030)&0.907(0.025)&0.968(0.011)&0.916(0.033)&0.917(0.045)&0.900(0.027)&0.898(0.022)&0.899(0.020)&0.964(0.008)&0.906(0.024)&0.908(0.025)\\
        \textbf{(Boosting, Boosting)}&0.897(0.036)&0.894(0.037)&0.896(0.025)&0.967(0.012)&0.908(0.040)&0.922(0.037)&0.902(0.023)&0.900(0.024)&0.901(0.015)&0.967(0.007)&0.894(0.025)&0.905(0.027)\\
        \midrule
        \multirow{2}{*}{Scenario 2}&\multicolumn{6}{c}{n=1000, B=500}&\multicolumn{6}{c}{n=3000, B=1500}\\
        \cmidrule{2-13}
            &$CR_{0}$&$CR_{1}$&$CR_{cITE}^{(1)}$&$CR_{cITE}^{(2)}$&$CR_{0,cITE}^{(3)}$&$CR_{1,cITE}^{(3)}$&$CR_{0}$&$CR_{1}$&$CR_{cITE}^{(1)}$&$CR_{cITE}^{(2)}$&$CR_{0,cITE}^{(3)}$&$CR_{1,cITE}^{(3)}$\\
        \midrule
        \textbf{(Logistics, Cox)}&0.906(0.039)&0.906(0.039)&0.906(0.028)&0.971(0.014)&0.907(0.046)&0.906(0.055)&0.902(0.026)&0.898(0.024)&0.900(0.019)&0.972(0.007)&0.904(0.022)&0.904(0.026)\\
        \textbf{(Boosting, Cox)}&0.896(0.047)&0.895(0.040)&0.896(0.034)&0.974(0.011)&0.911(0.036)&0.913(0.039)&0.890(0.027)&0.898(0.030)&0.893(0.020)&0.971(0.007)&0.900(0.029)&0.904(0.026)\\
        \textbf{(Logistics, Boosting)}&0.907(0.044)&0.911(0.036)&0.908(0.028)&0.972(0.013)&0.915(0.040)&0.912(0.042)&0.904(0.027)&0.895(0.028)&0.900(0.018)&0.972(0.008)&0.902(0.025)&0.908(0.025)\\
        \textbf{(Boosting, Boosting)}&0.906(0.044)&0.898(0.051)&0.903(0.032)&0.976(0.011)&0.902(0.053)&0.915(0.045)&0.897(0.026)&0.890(0.032)&0.894(0.022)&0.972(0.008)&0.897(0.025)&0.903(0.026)\\
        \midrule
        \multirow{2}{*}{Scenario 3}&\multicolumn{6}{c}{n=1000, B=500}&\multicolumn{6}{c}{n=3000, B=1500}\\
        \cmidrule{2-13}
            &$CR_{0}$&$CR_{1}$&$CR_{cITE}^{(1)}$&$CR_{cITE}^{(2)}$&$CR_{0,cITE}^{(3)}$&$CR_{1,cITE}^{(3)}$&$CR_{0}$&$CR_{1}$&$CR_{cITE}^{(1)}$&$CR_{cITE}^{(2)}$&$CR_{0,cITE}^{(3)}$&$CR_{1,cITE}^{(3)}$\\
        \midrule
        \textbf{(Logistics, Cox)}&0.900(0.036)&0.910(0.036)&0.904(0.024)&0.979(0.006)&0.905(0.022)&0.906(0.034)&0.897(0.023)&0.905(0.031)&0.900(0.019)&0.977(0.005)&0.904(0.012)&0.904(0.019)\\
        \textbf{(Boosting, Cox)}&0.898(0.039)&0.902(0.043)&0.899(0.031)&0.978(0.007)&0.893(0.025)&0.911(0.036)&0.894(0.026)&0.898(0.029)&0.896(0.020)&0.977(0.005)&0.896(0.014)&0.907(0.022)\\
        \textbf{(Logistics, Boosting)}&0.903(0.041)&0.910(0.043)&0.906(0.030)&0.980(0.007)&0.900(0.023)&0.910(0.037)&0.900(0.025)&0.907(0.025)&0.903(0.017)&0.977(0.004)&0.902(0.014)&0.907(0.023)\\
        \textbf{(Boosting, Boosting)}&0.901(0.041)&0.900(0.045)&0.900(0.028)&0.978(0.008)&0.896(0.024)&0.909(0.039)&0.898(0.025)&0.900(0.029)&0.899(0.019)&0.977(0.005)&0.895(0.016)&0.903(0.020)"\\
        \midrule
        \multirow{2}{*}{Scenario 4}&\multicolumn{6}{c}{n=1000, B=500}&\multicolumn{6}{c}{n=3000, B=1500}\\
        \cmidrule{2-13}
            &$CR_{0}$&$CR_{1}$&$CR_{cITE}^{(1)}$&$CR_{cITE}^{(2)}$&$CR_{0,cITE}^{(3)}$&$CR_{1,cITE}^{(3)}$&$CR_{0}$&$CR_{1}$&$CR_{cITE}^{(1)}$&$CR_{cITE}^{(2)}$&$CR_{0,cITE}^{(3)}$&$CR_{1,cITE}^{(3)}$\\
        \midrule
        \textbf{(Logistics, Cox)}&0.896(0.030)&0.908(0.022)&0.900(0.022)&0.966(0.010)&0.896(0.039)&0.929(0.031)&0.895(0.020)&0.908(0.014)&0.899(0.014)&0.965(0.006)&0.877(0.026)&0.926(0.018)\\
        \textbf{(Boosting, Cox)}&0.897(0.031)&0.901(0.028)&0.898(0.023)&0.965(0.010)&0.908(0.041)&0.915(0.036)&0.899(0.020)&0.902(0.017)&0.900(0.014)&0.965(0.007)&0.899(0.021)&0.908(0.021)\\
        \textbf{(Logistics, Boosting)}&0.896(0.029)&0.912(0.020)&0.902(0.020)&0.967(0.009)&0.891(0.042)&0.934(0.028)&0.896(0.021)&0.904(0.015)&0.899(0.015)&0.965(0.007)&0.879(0.027)&0.925(0.018)\\
        \textbf{(Boosting, Boosting)}&0.903(0.032)&0.901(0.032)&0.902(0.024)&0.965(0.012)&0.916(0.039)&0.917(0.035)&0.901(0.022)&0.900(0.019)&0.901(0.015)&0.965(0.006)&0.903(0.025)&0.909(0.019)\\
        \midrule
        \multirow{2}{*}{Scenario 5}&\multicolumn{6}{c}{n=1000, B=500}&\multicolumn{6}{c}{n=3000, B=1500}\\
        \cmidrule{2-13}
            &$CR_{0}$&$CR_{1}$&$CR_{cITE}^{(1)}$&$CR_{cITE}^{(2)}$&$CR_{0,cITE}^{(3)}$&$CR_{1,cITE}^{(3)}$&$CR_{0}$&$CR_{1}$&$CR_{cITE}^{(1)}$&$CR_{cITE}^{(2)}$&$CR_{0,cITE}^{(3)}$&$CR_{1,cITE}^{(3)}$\\
        \midrule
        \textbf{(Logistics, Cox)}&0.884(0.032)&0.915(0.021)&0.895(0.023)&0.971(0.011)&0.891(0.047)&0.924(0.032)&0.886(0.020)&0.910(0.016)&0.894(0.014)&0.970(0.006)&0.893(0.026)&0.919(0.021)\\
        \textbf{(Boosting, Cox)}&0.895(0.039)&0.903(0.033)&0.897(0.029)&0.971(0.011)&0.910(0.042)&0.915(0.037)&0.894(0.025)&0.897(0.019)&0.895(0.018)&0.971(0.006)&0.902(0.021)&0.908(0.023)\\
        \textbf{(Logistics, Boosting)}&0.895(0.032)&0.911(0.026)&0.901(0.023)&0.972(0.013)&0.891(0.061)&0.921(0.035)&0.883(0.020)&0.910(0.016)&0.892(0.016)&0.971(0.007)&0.891(0.022)&0.914(0.023)\\
        \textbf{(Boosting, Boosting)}&0.902(0.042)&0.902(0.033)&0.902(0.030)&0.975(0.010)&0.904(0.044)&0.902(0.037)&0.894(0.030)&0.895(0.018)&0.895(0.021)&0.972(0.008)&0.899(0.024)&0.904(0.023)\\
        \bottomrule
    \end{tabular}\label{tb:1}}
    \end{center}
\end{table}

\begin{figure}[H]
\caption{Performance evaluation for Scenario 1 under a 25\% uniform censoring rate. Left: Boxplot of prediction interval lengths across four weighting methods (Logistics-Cox, Boosting-Cox, Logistics-Boosting, Boosting-Boosting). Right: Conditional coverage rates as a function of $\Phi(X_{1})$ evaluated using the Boosting-Boosting method. Solid blue curves represent the median coverage across 100 replications, shaded regions correspond to the 5th and 95th empirical percentile range,  and the red horizontal line denotes the nominal 90\% target coverage rate. }
\label{fig:length_cond_S3}

\begin{subfigure}{0.45\textwidth}
 \includegraphics[width=\textwidth]{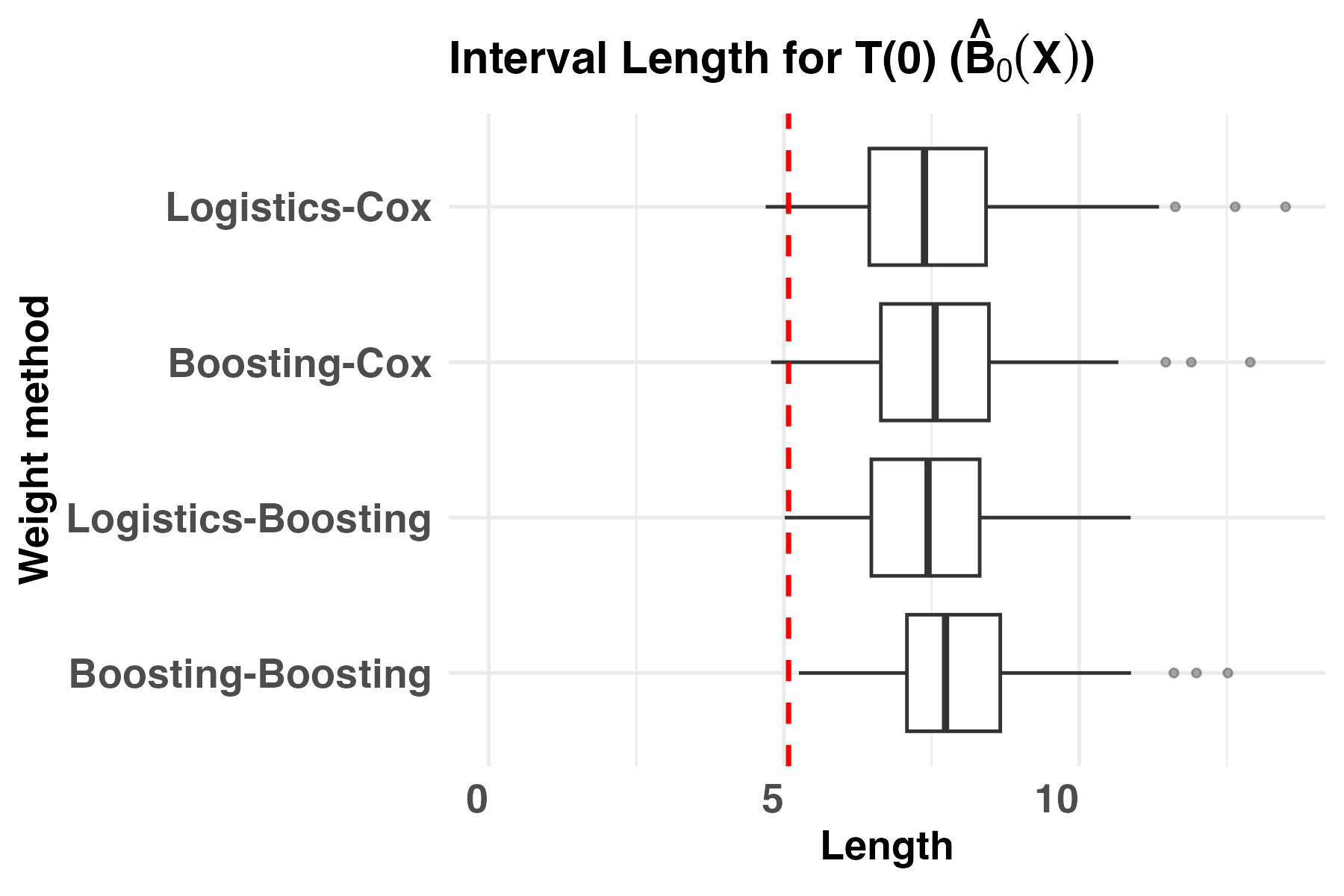}
\end{subfigure}
\begin{subfigure}{0.45\textwidth}
 \includegraphics[width=\textwidth]{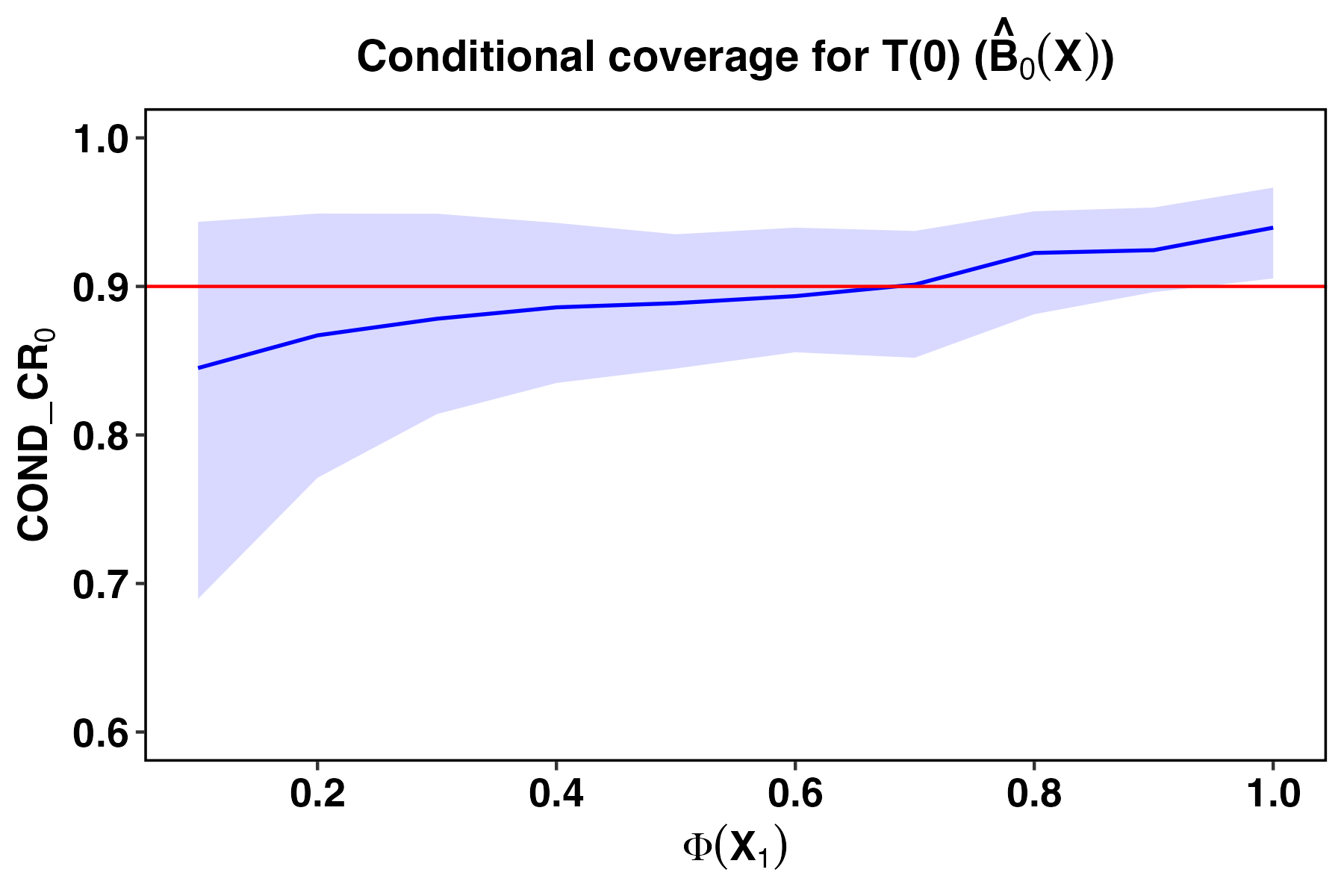}
\end{subfigure}

\begin{subfigure}{0.45\textwidth}
 \includegraphics[width=\textwidth]{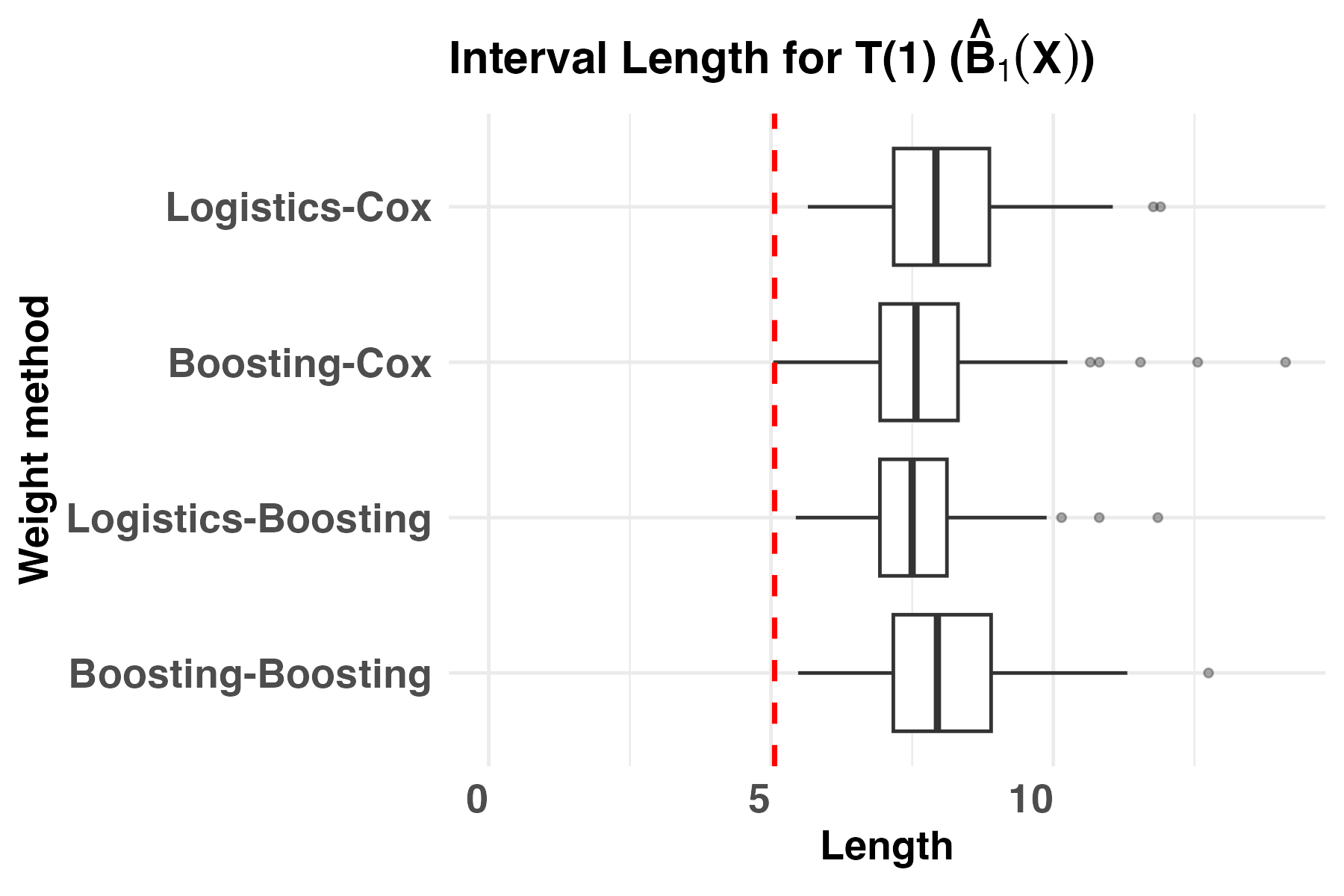}
\end{subfigure}
\begin{subfigure}{0.45\textwidth}
 \includegraphics[width=\textwidth]{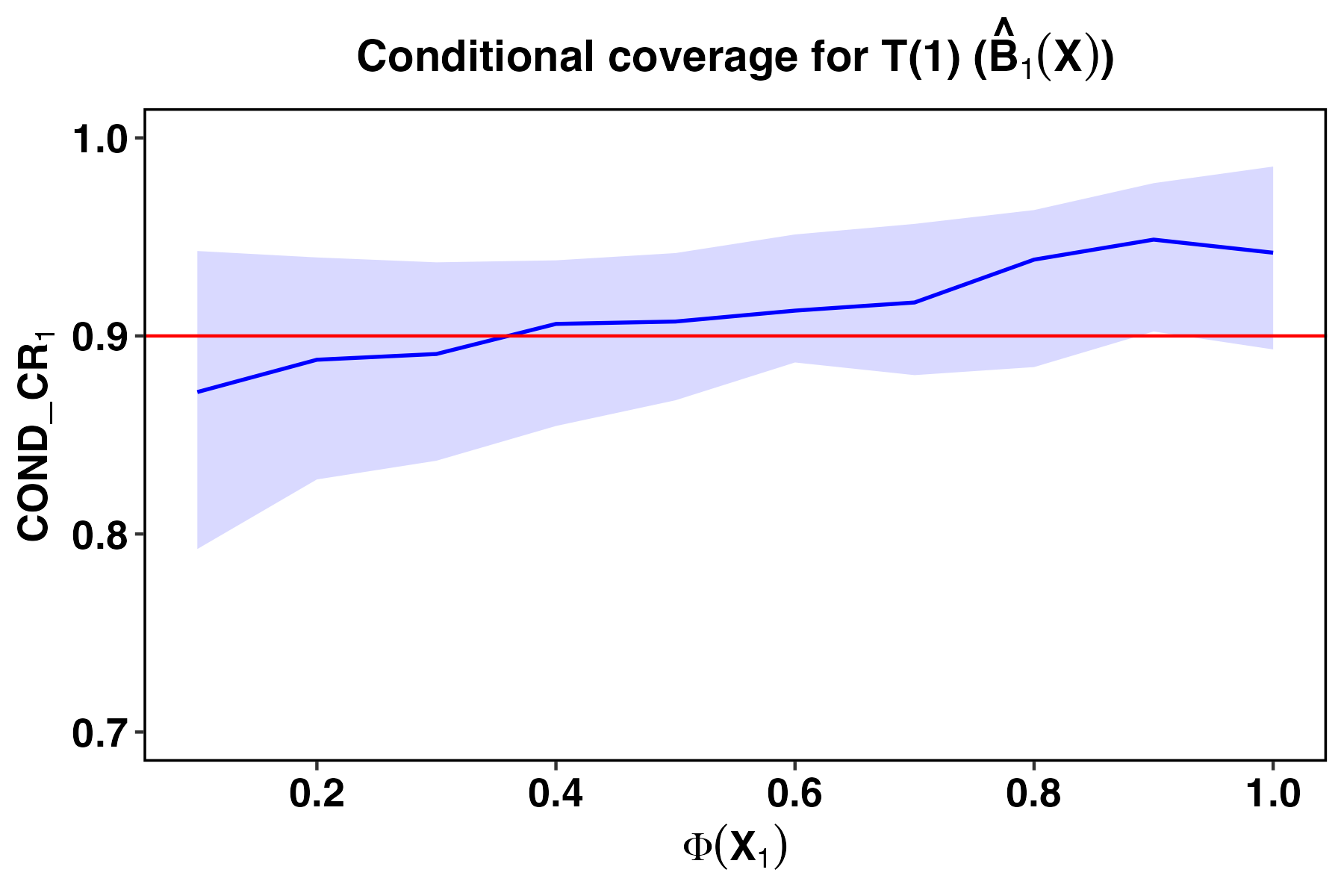}
\end{subfigure}

\begin{subfigure}{0.45\textwidth}
 \includegraphics[width=\textwidth]{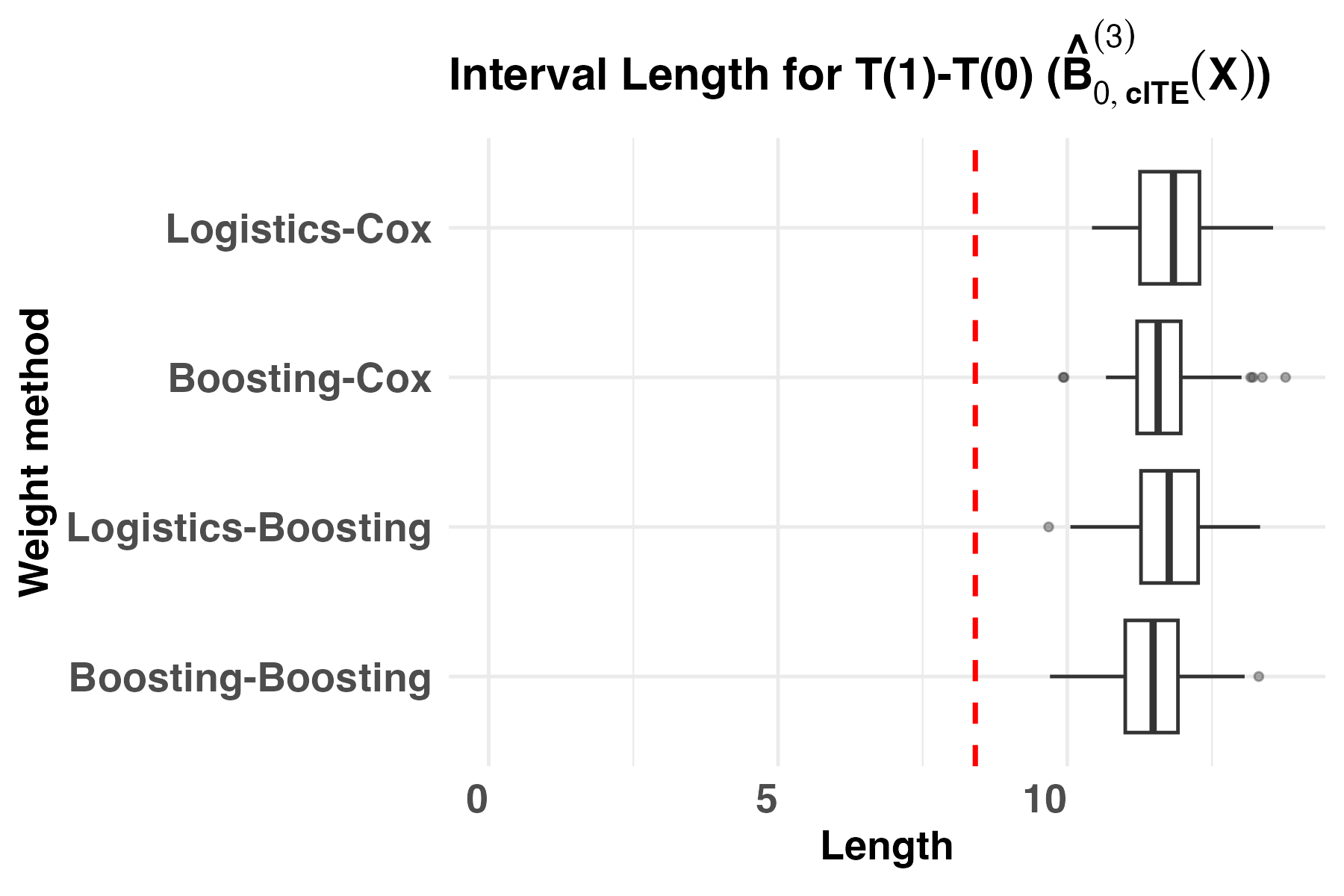}
\end{subfigure}
\begin{subfigure}{0.45\textwidth}
 \includegraphics[width=\textwidth]{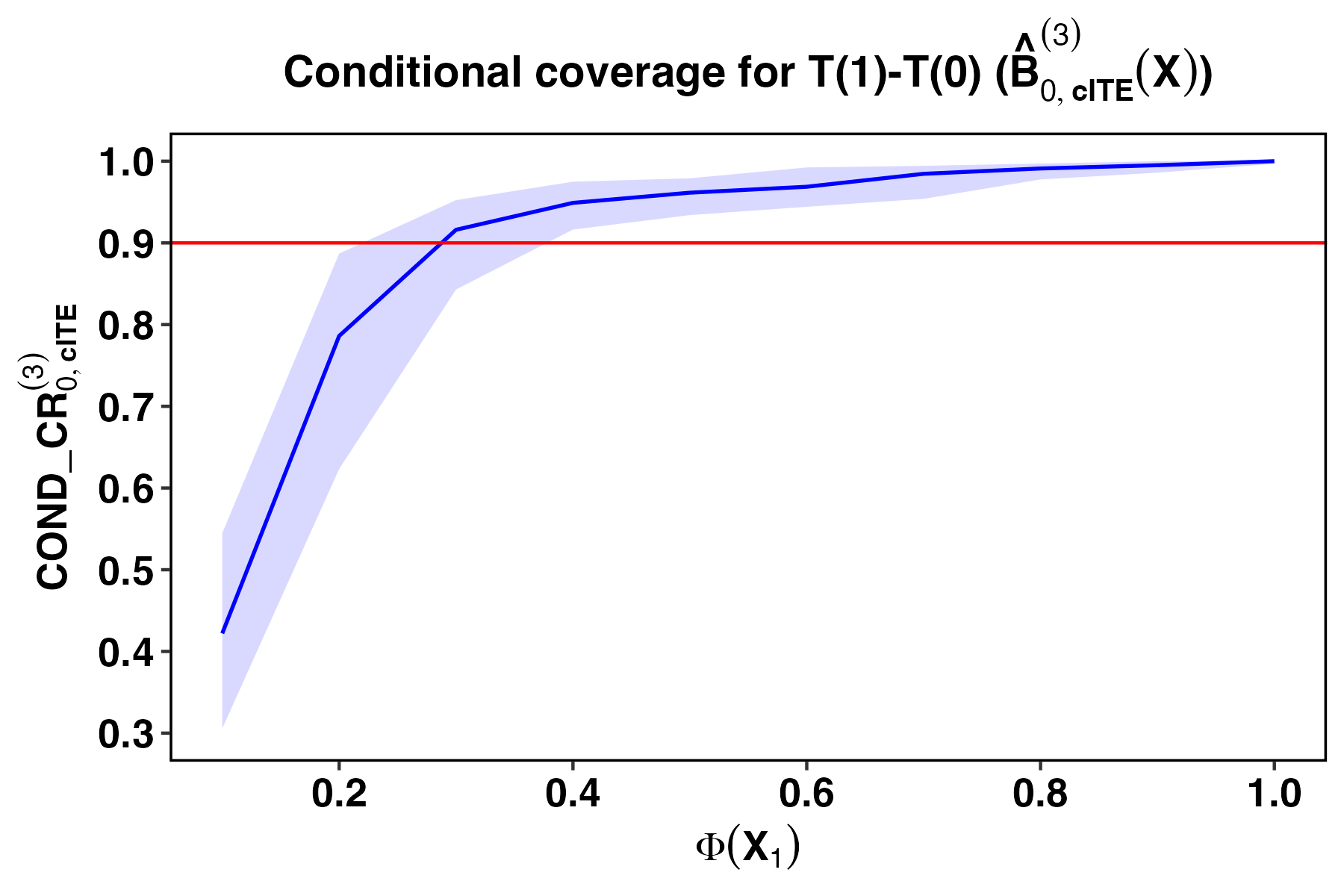}
\end{subfigure}

\begin{subfigure}{0.45\textwidth}
 \includegraphics[width=\textwidth]{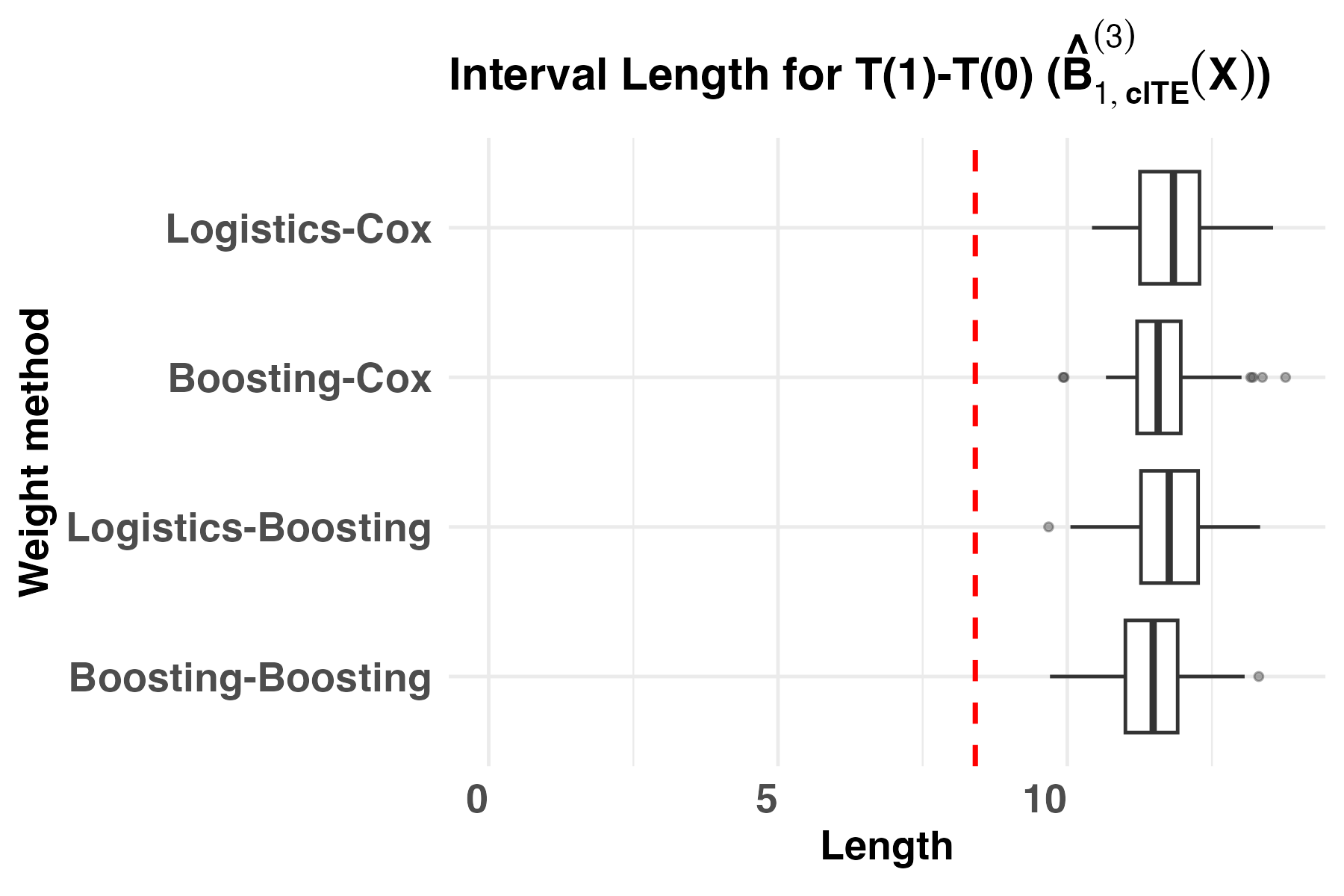}
\end{subfigure}
\begin{subfigure}{0.45\textwidth}
 \includegraphics[width=\textwidth]{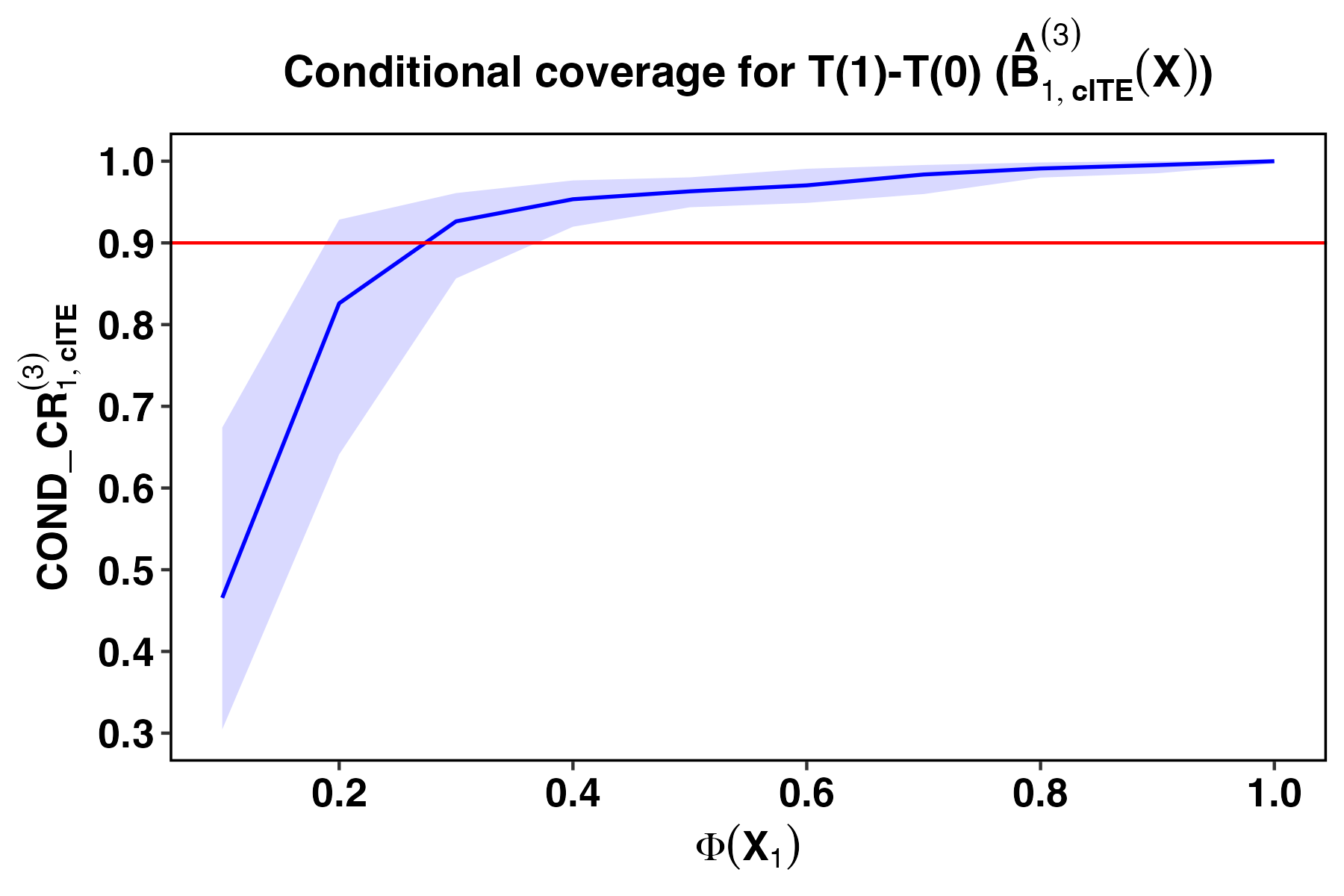}
\end{subfigure}
\end{figure}

\begin{figure}[H]
\caption{Performance evaluation for Scenario 5 under a 25\% uniform censoring rate. Left: Boxplot of prediction interval lengths across four weighting methods (Logistics-Cox, Boosting-Cox, Logistics-Boosting, Boosting-Boosting). Right: Conditional coverage rates as a function of $\Phi(X_{1})$ evaluated using the Boosting-Boosting method. Solid blue curves represent the median coverage across 100 replications, shaded regions correspond to the 5th–95th percentile empirical range, and the red horizontal line denotes the nominal 90\% target coverage rate. } \label{fig:length_cond_S5}

\begin{subfigure}{0.45\textwidth}
 \includegraphics[width=\textwidth]{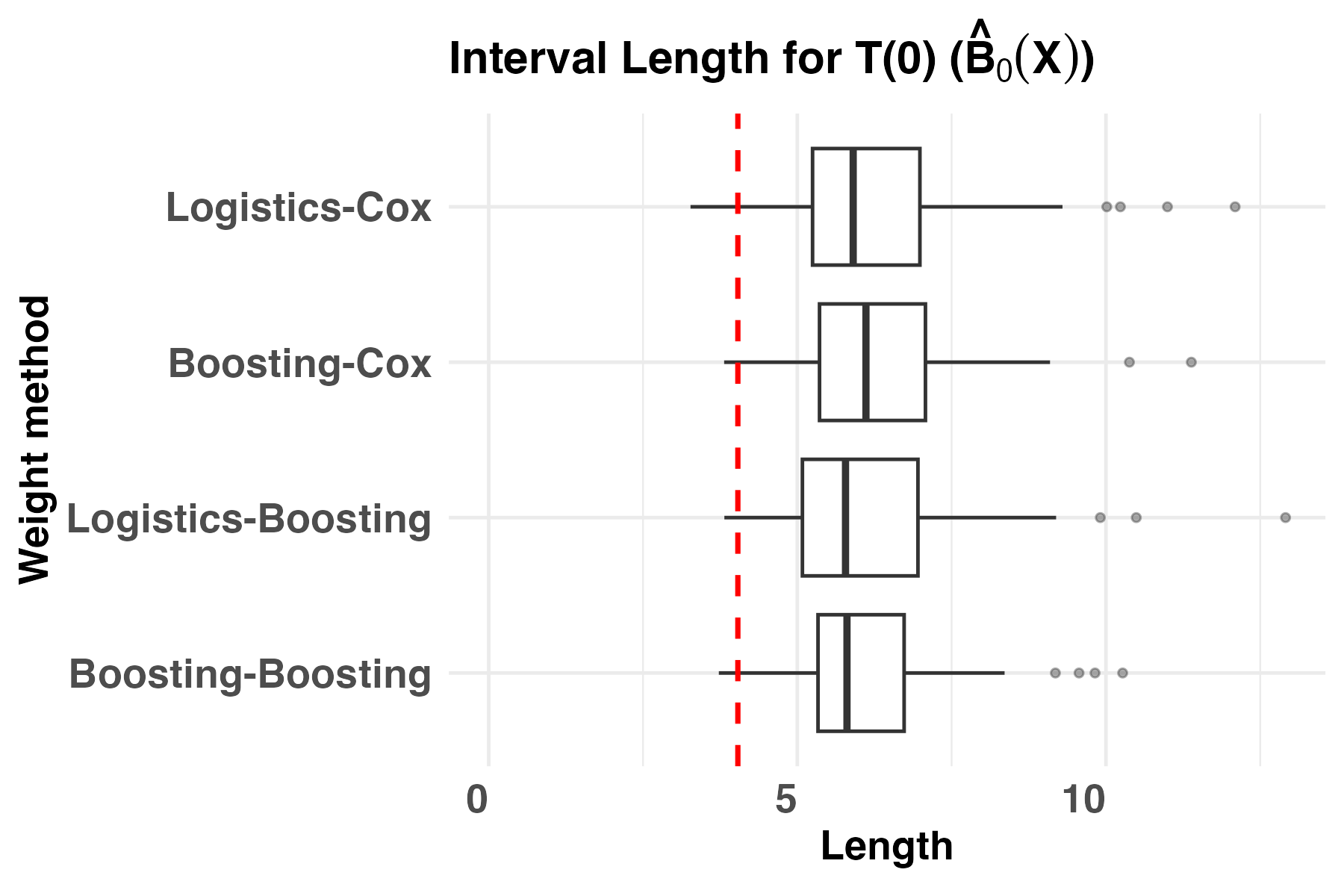}
\end{subfigure}
\begin{subfigure}{0.45\textwidth}
 \includegraphics[width=\textwidth]{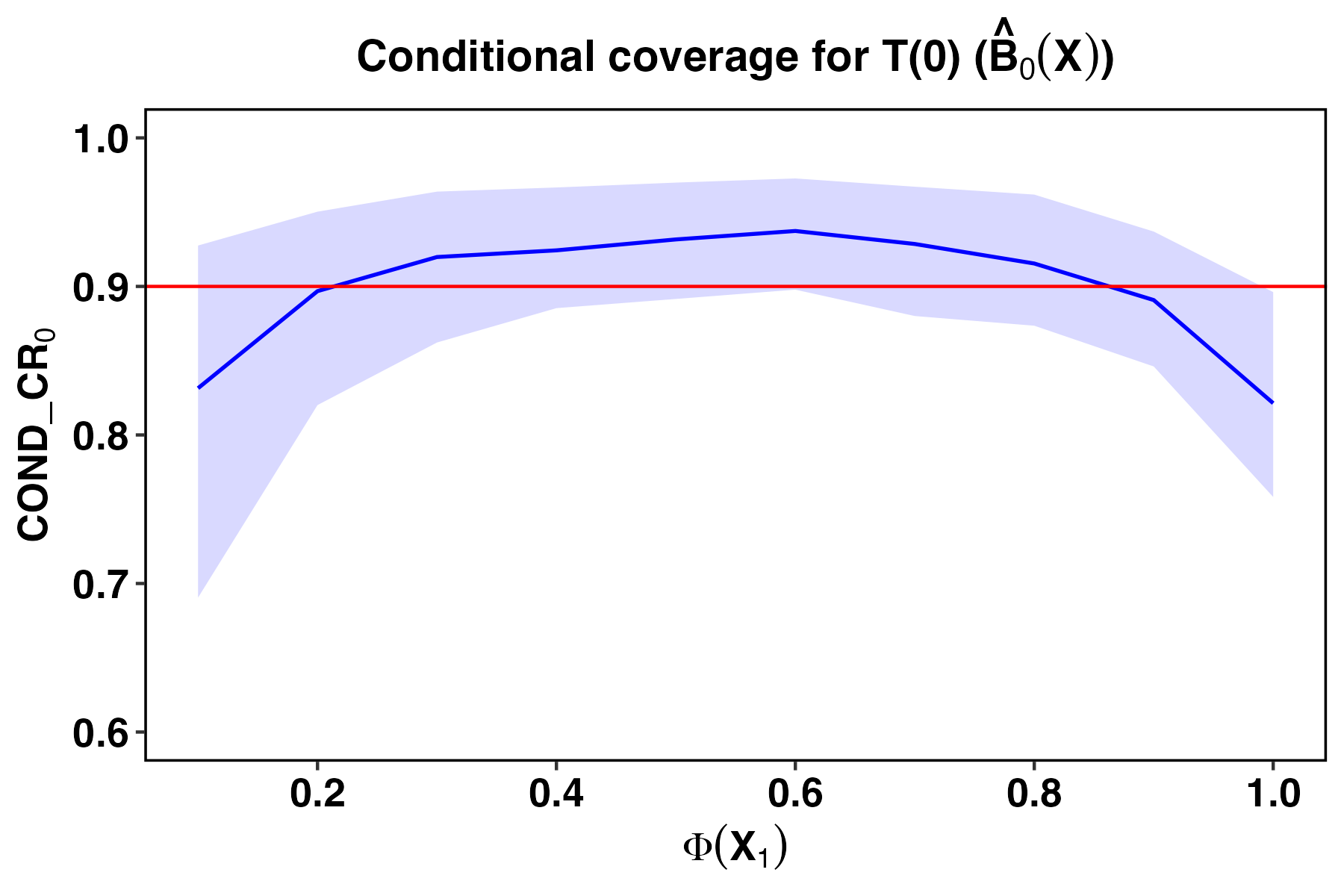}
\end{subfigure}

\begin{subfigure}{0.45\textwidth}
 \includegraphics[width=\textwidth]{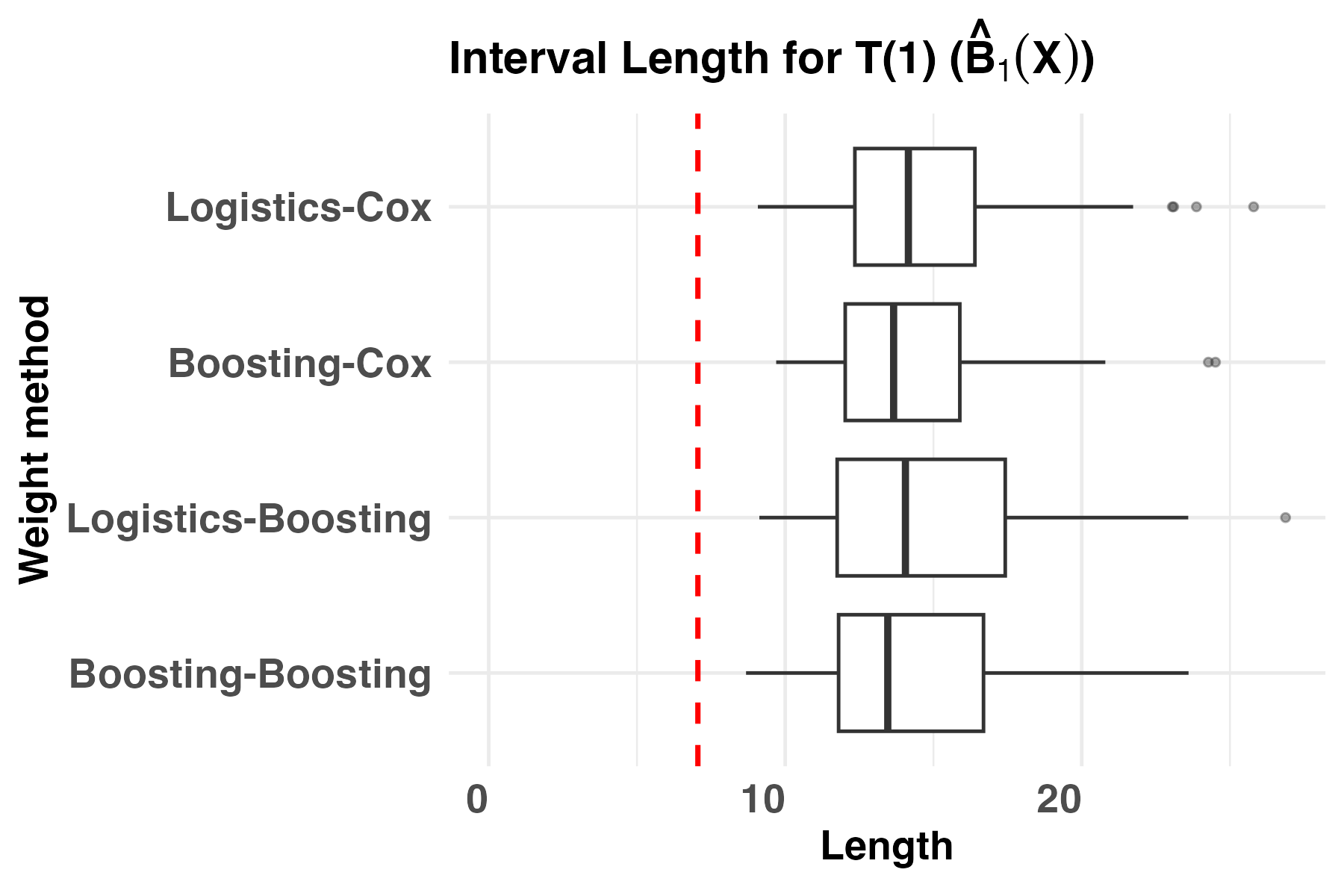}
\end{subfigure}
\begin{subfigure}{0.45\textwidth}
 \includegraphics[width=\textwidth]{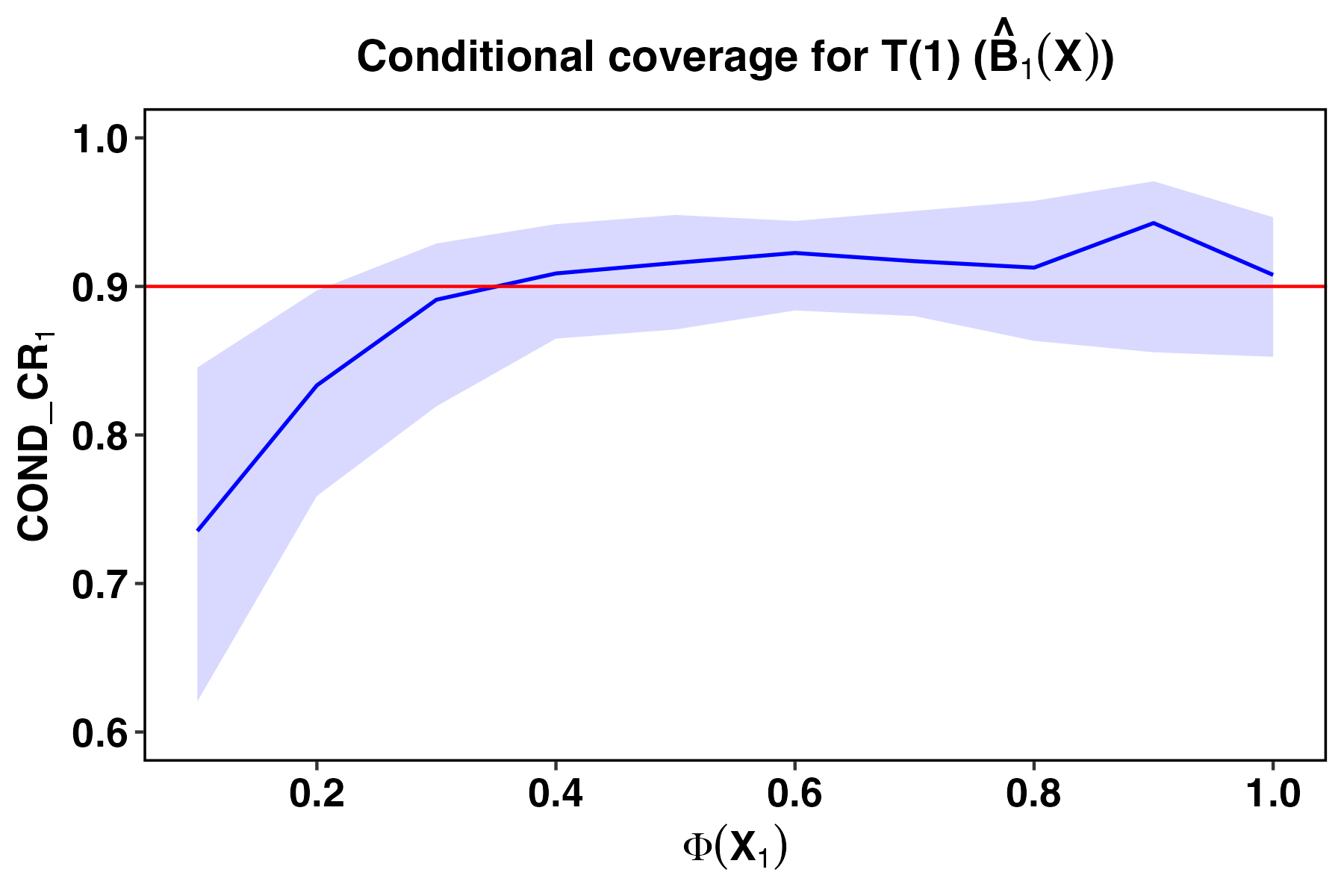}
\end{subfigure}

\begin{subfigure}{0.45\textwidth}
 \includegraphics[width=\textwidth]{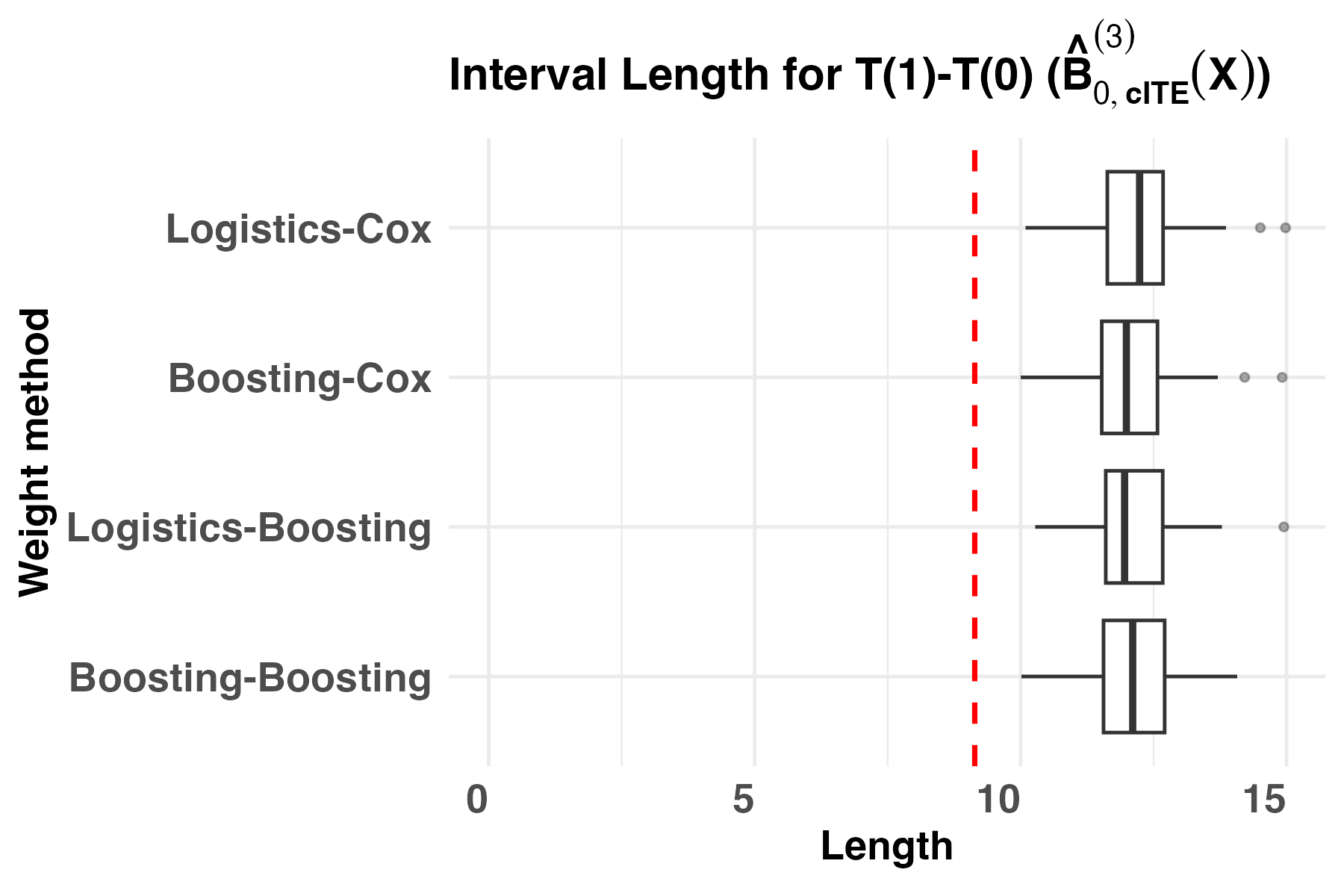}
\end{subfigure}
\begin{subfigure}{0.45\textwidth}
 \includegraphics[width=\textwidth]{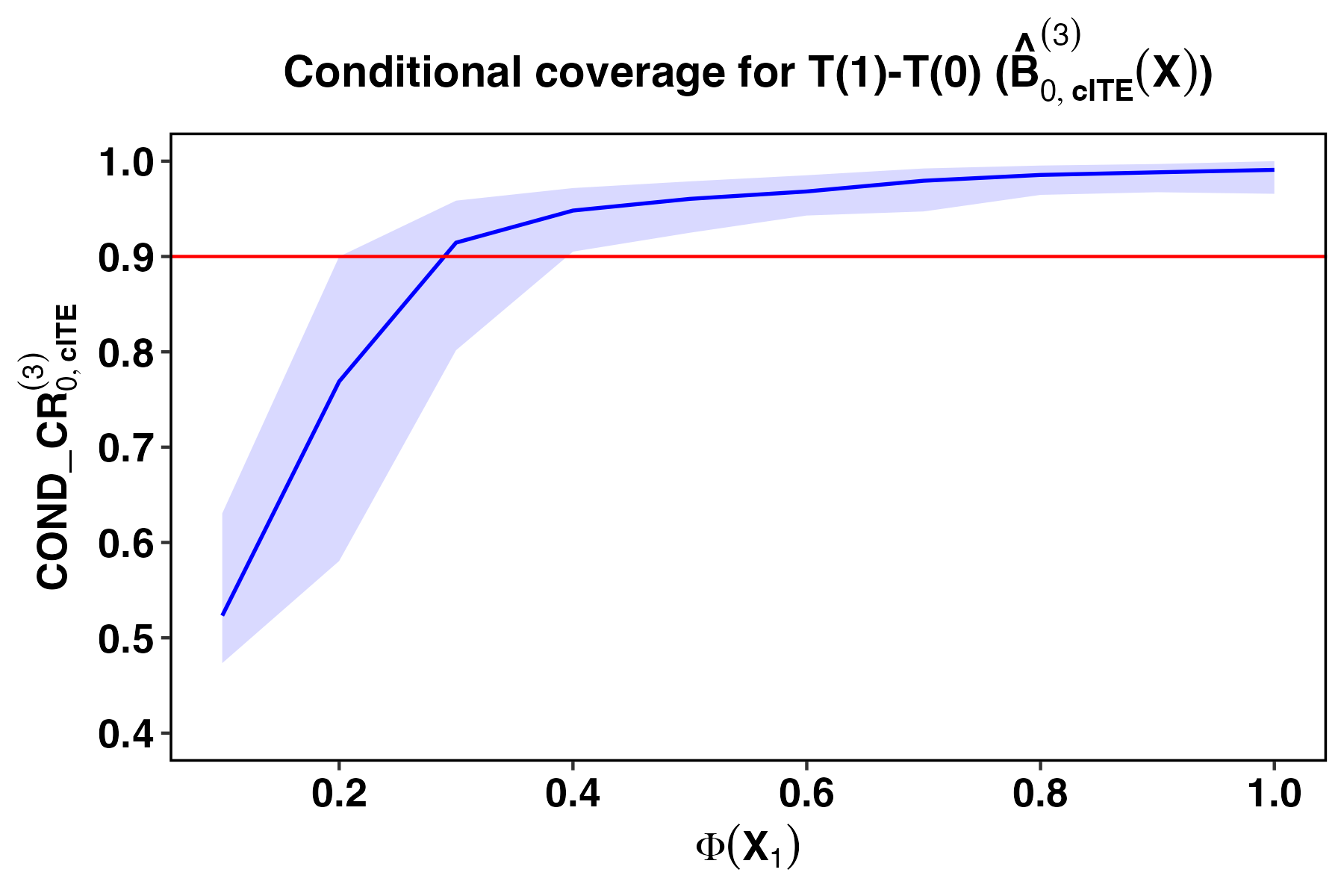}
\end{subfigure}

\begin{subfigure}{0.45\textwidth}
 \includegraphics[width=\textwidth]{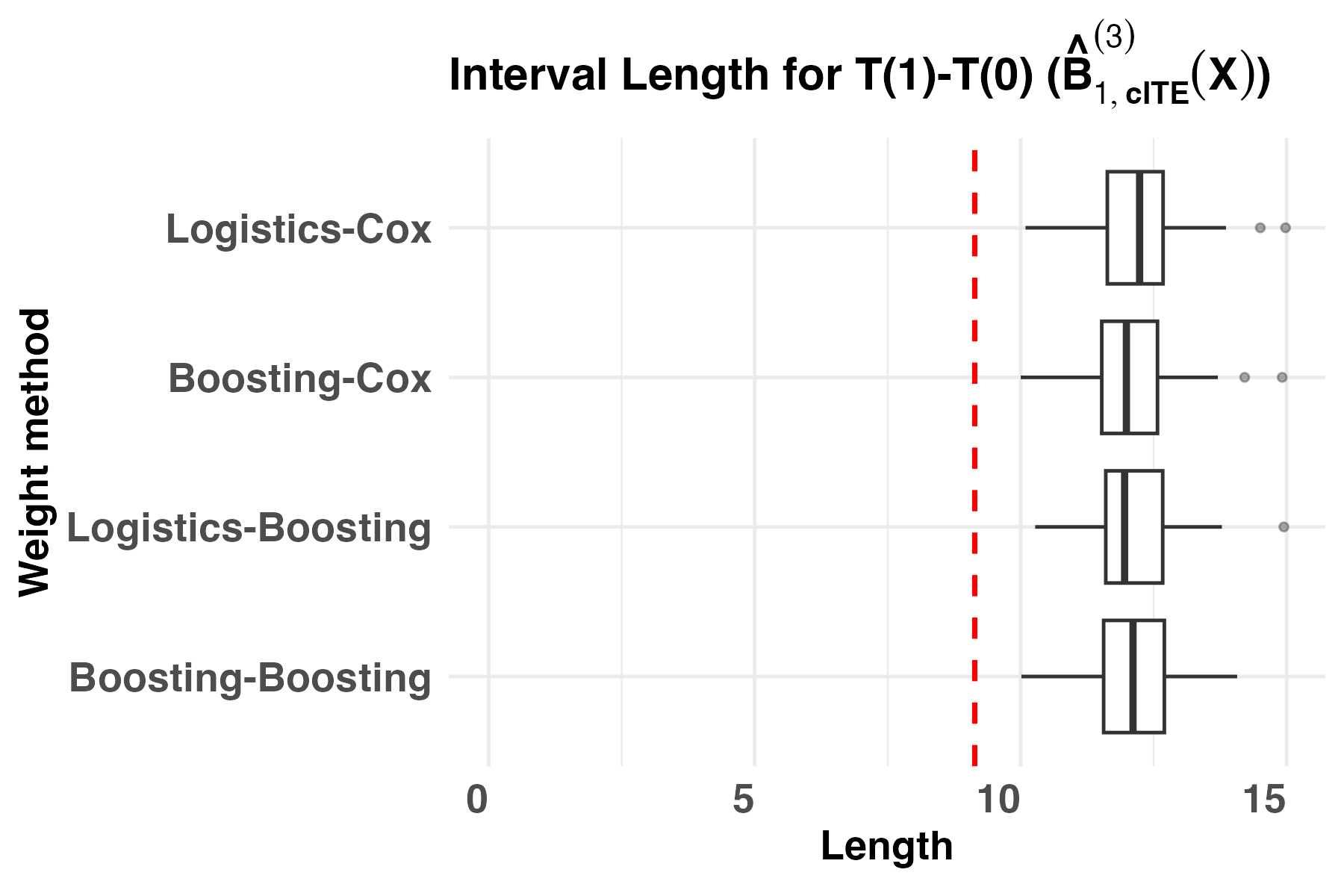}
\end{subfigure}
\begin{subfigure}{0.45\textwidth}
 \includegraphics[width=\textwidth]{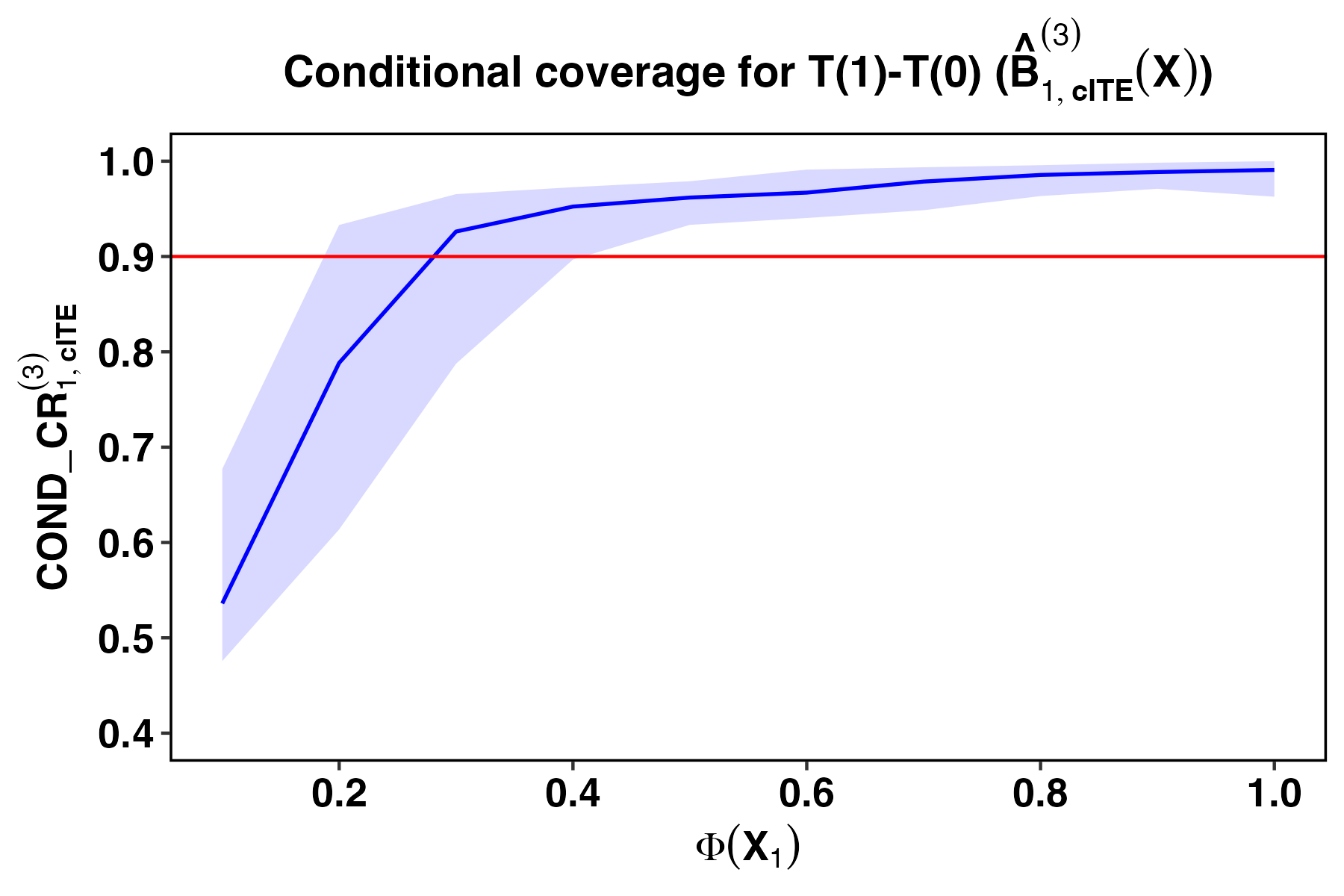}
\end{subfigure}
\end{figure}

\begin{table}[H]
    \begin{center}
    \caption{Summary statistics of patients in the CIBMTR dataset: whole dataset, ritux group and control group}
    \label{tab:realdata_summary}
    \scriptsize
    \begin{tabular}{ccccc}
        \toprule
        Variable&&Entrie sample&Ritux group& Control group\\
        \midrule
        \multirow{2}{5em}{Age$>$55}&No&543(57.3\%)&74(45.1\%)&469(59.8\%)\\
        &Yes&405(42.7\%)&90(54.9\%)&315(40.2\%)\\
        \hline
        \multirow{5}{5em}{Number of chemo regimen}&1&128(13.5\%)&12(7.3\%)&116(14.8\%)\\
        &2&413(43.6\%)&58(35.4\%)&355(45.3\%)\\
        &3&290(30.6\%)&61(37.2\%)&229(29.2\%)\\
        &4&96(10.1\%)&31(18.9\%)&65(8.3\%)\\
        &5&21(2.2\%)&2(1.2\%)&19(2.4\%)\\
        \hline
        \multirow{7}{5em}{Status}&PIF sensitive&172(18.1\%)&31(18.9\%)&141(18.0\%)\\
        &PIF resistant&51(5.4\%)&10(6.1\%)&41(5.2\%)\\
        &CR1&158(16.7\%)&36(22.0\%)&122(15.6\%)\\
        &REL sensitive&291(30.7\%)&43(26.2\%)&248(31.6\%)\\
        &REL resistant&65(6.9\%)&12(7.3\%)&53(6.8\%)\\
        &CR2+&154(16.2\%)&32(19.5\%)&122(15.6\%)\\
        &Other&57(6.0\%)&0(0.0\%)&57(7.3\%)\\
        \hline
        \multirow{2}{5em}{Karnofsky score}&$<90\%$&354(37.3\%)&63(38.4\%)&291(37.1\%)\\
        &$<90-100\%$&594(62.7\%)&101(61.6\%)&493(62.9\%)\\
        \hline
        \multirow{2}{5em}{Event}&Progression or death&608(64.1\%)&82(50.0\%)&526(67.1\%)\\
        &Censoring&340(35.9\%)&82(50.0\%)&258(32.9\%)\\
        \hline
        \multirow{1}{5em}{Total}&Sample size&948&164&784\\
       \bottomrule
    \end{tabular}\label{tb:2}
    \end{center}
\end{table}

\begin{figure}
\caption{90\% level prediction interval for potential outcome of patients who receive the number of chemo regimen $\geq$ 2 and are in the REL or PIF resistant status under different age and karnofsky score: age$>$55+karnofsky score $\geq$ 90; age$>$55+karnofsky score $<$90; age$\leq$55+karnofsky score $\geq$90; age$\leq$55+karnofsky score $<$90.}
\label{fig:real_potential}
\begin{subfigure}{\textwidth}
 \includegraphics[width=\textwidth]{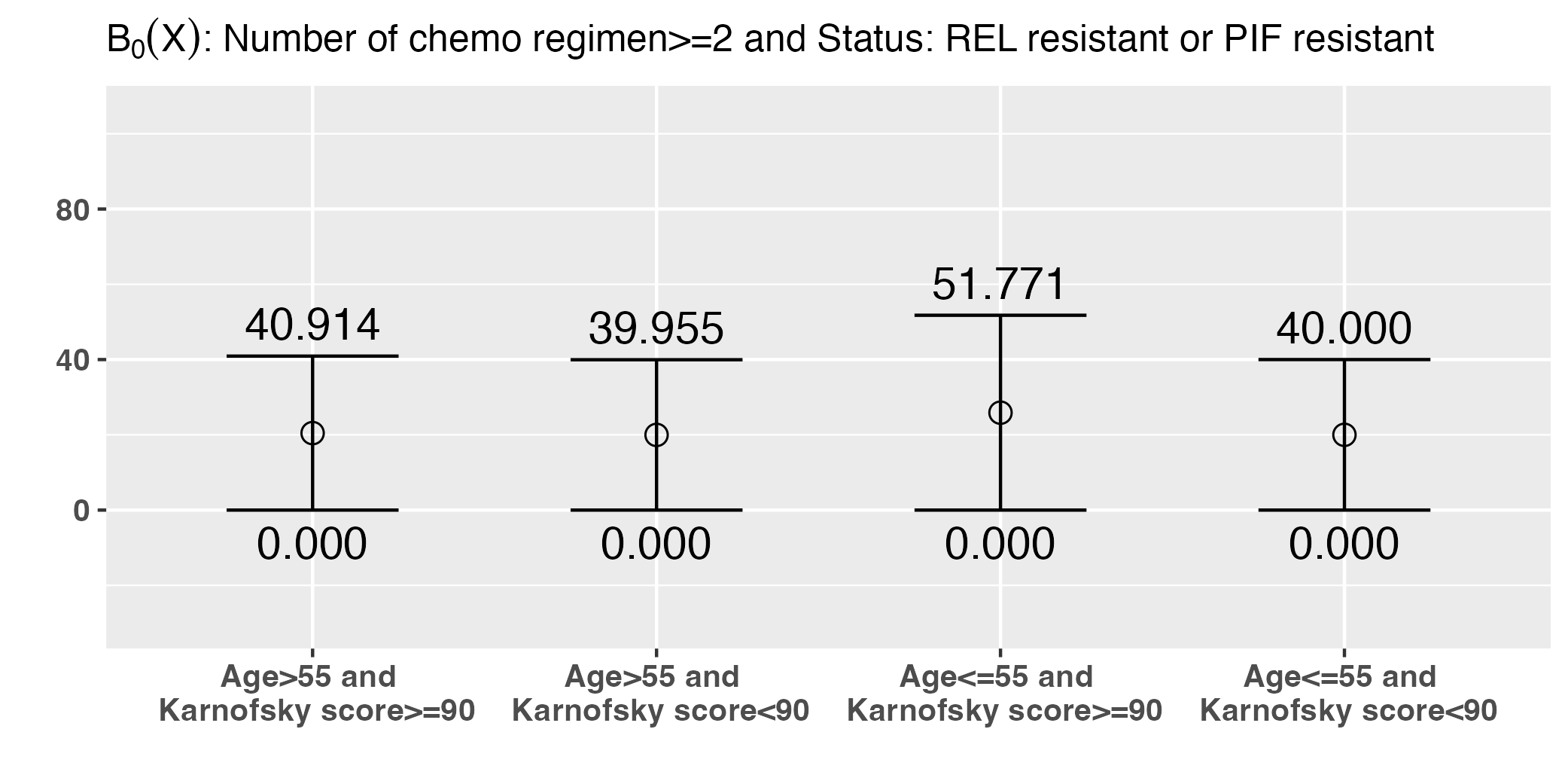}
\end{subfigure}
\begin{subfigure}{\textwidth}
 \includegraphics[width=\textwidth]{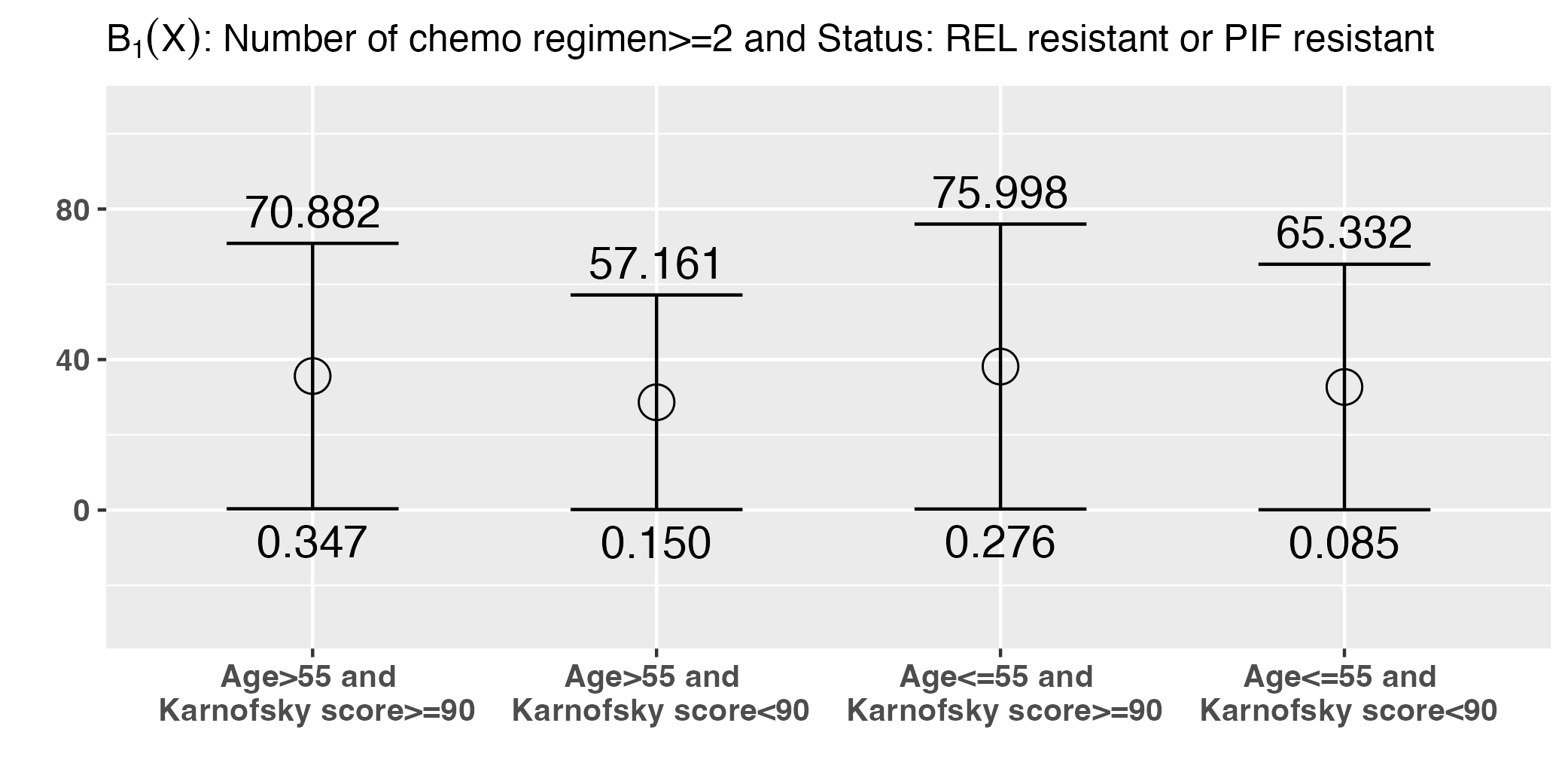}
\end{subfigure}
\end{figure}

\begin{figure}
\caption{Figure 4: 90\% level prediction interval for ITE of patients who receive the number of chemo regimen $\geq$ 2 and are in the REL or PIF resistant status under different age and karnofsky score: age$>$55+karnofsky score $\geq$ 90; age$>$55+karnofsky score $<$90; age$\leq$55+karnofsky score $\geq$90; age$\leq$55+karnofsky score $<$90.}
\label{fig:real_cITE}
\begin{subfigure}{\textwidth}
 \includegraphics[width=\textwidth,height=0.3\textheight]{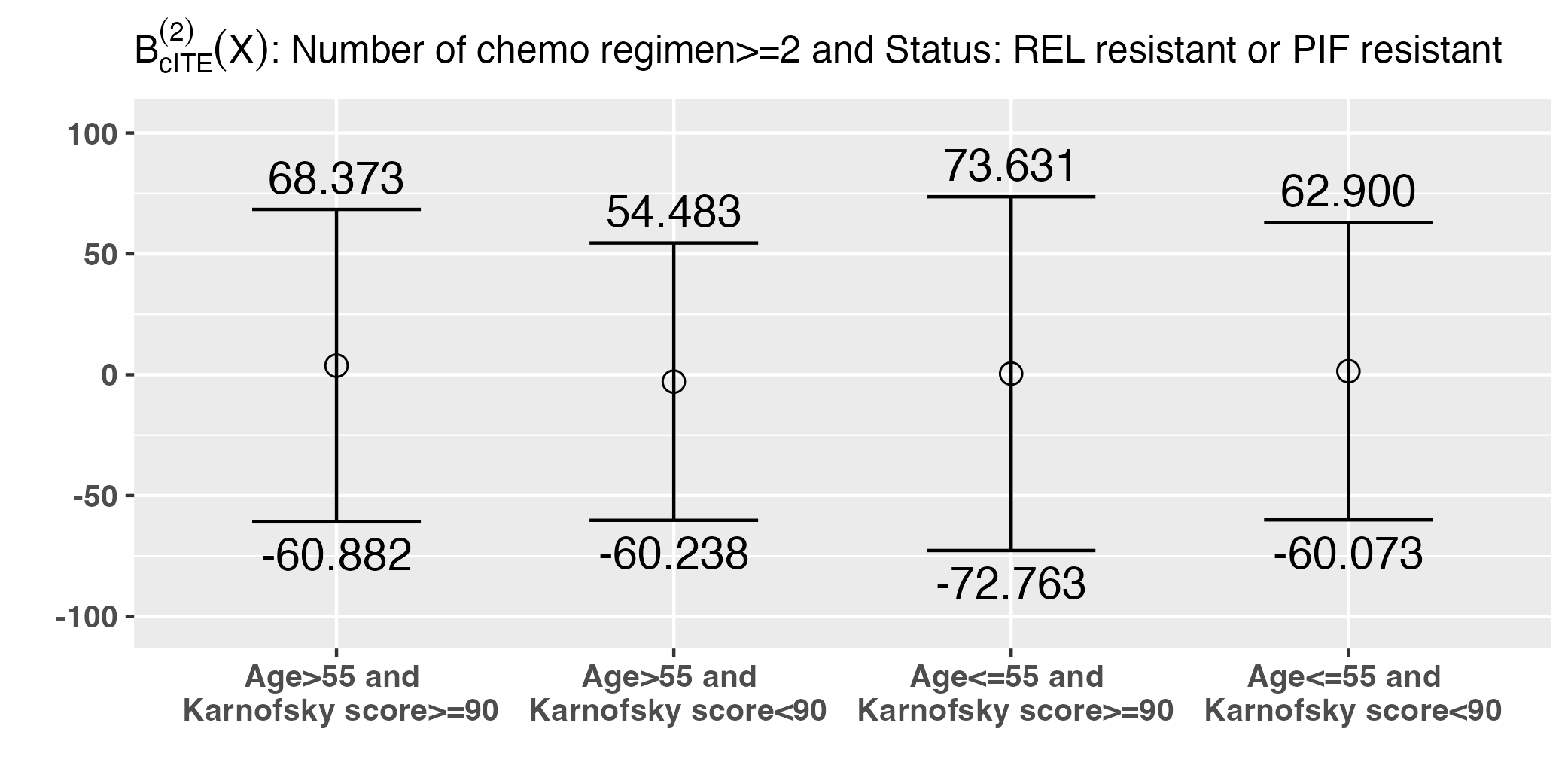}
\end{subfigure}
\begin{subfigure}{\textwidth}
 \includegraphics[width=\textwidth,height=0.3\textheight]{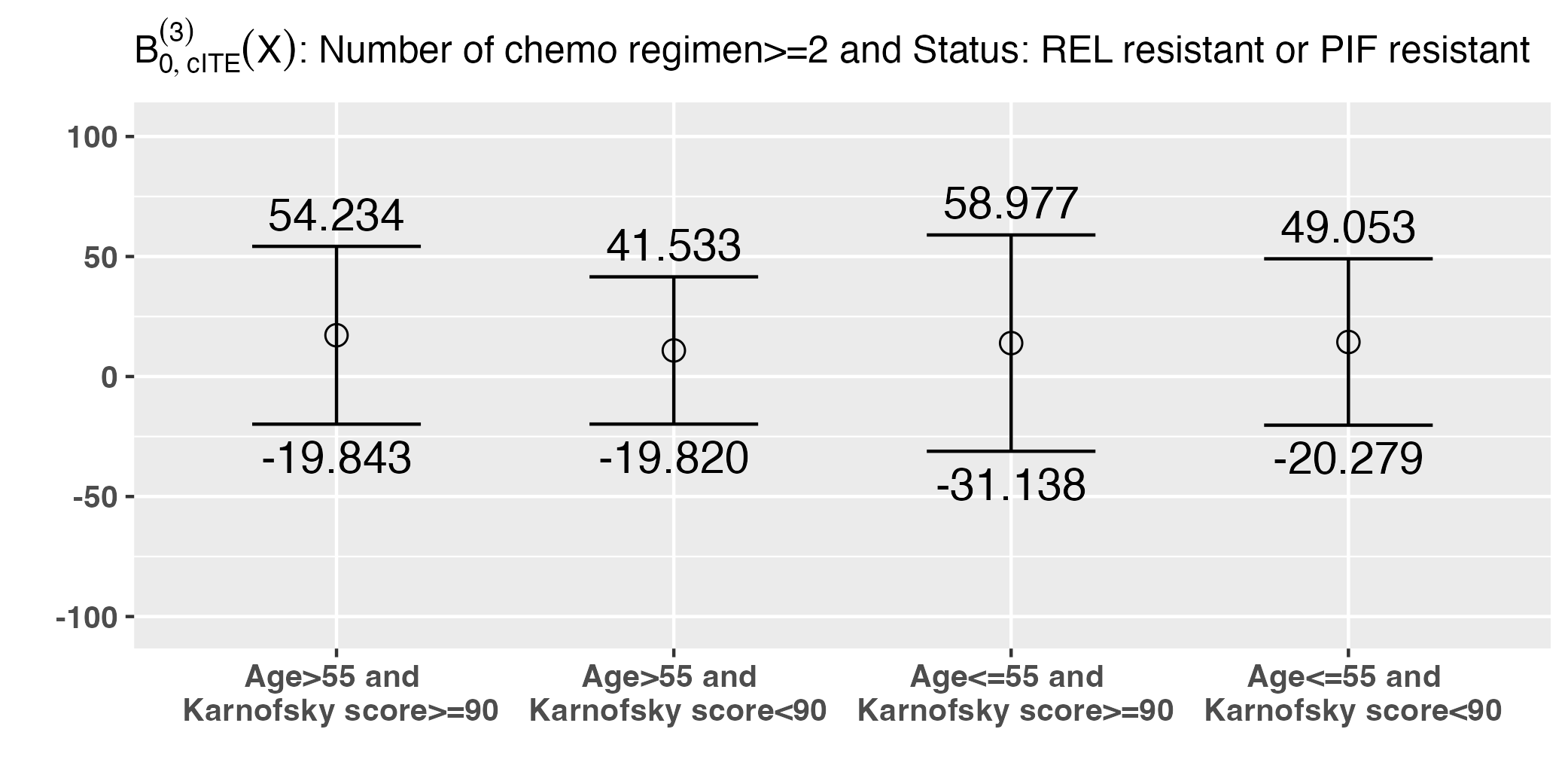}
\end{subfigure}
\begin{subfigure}{\textwidth}
 \includegraphics[width=\textwidth,height=0.3\textheight]{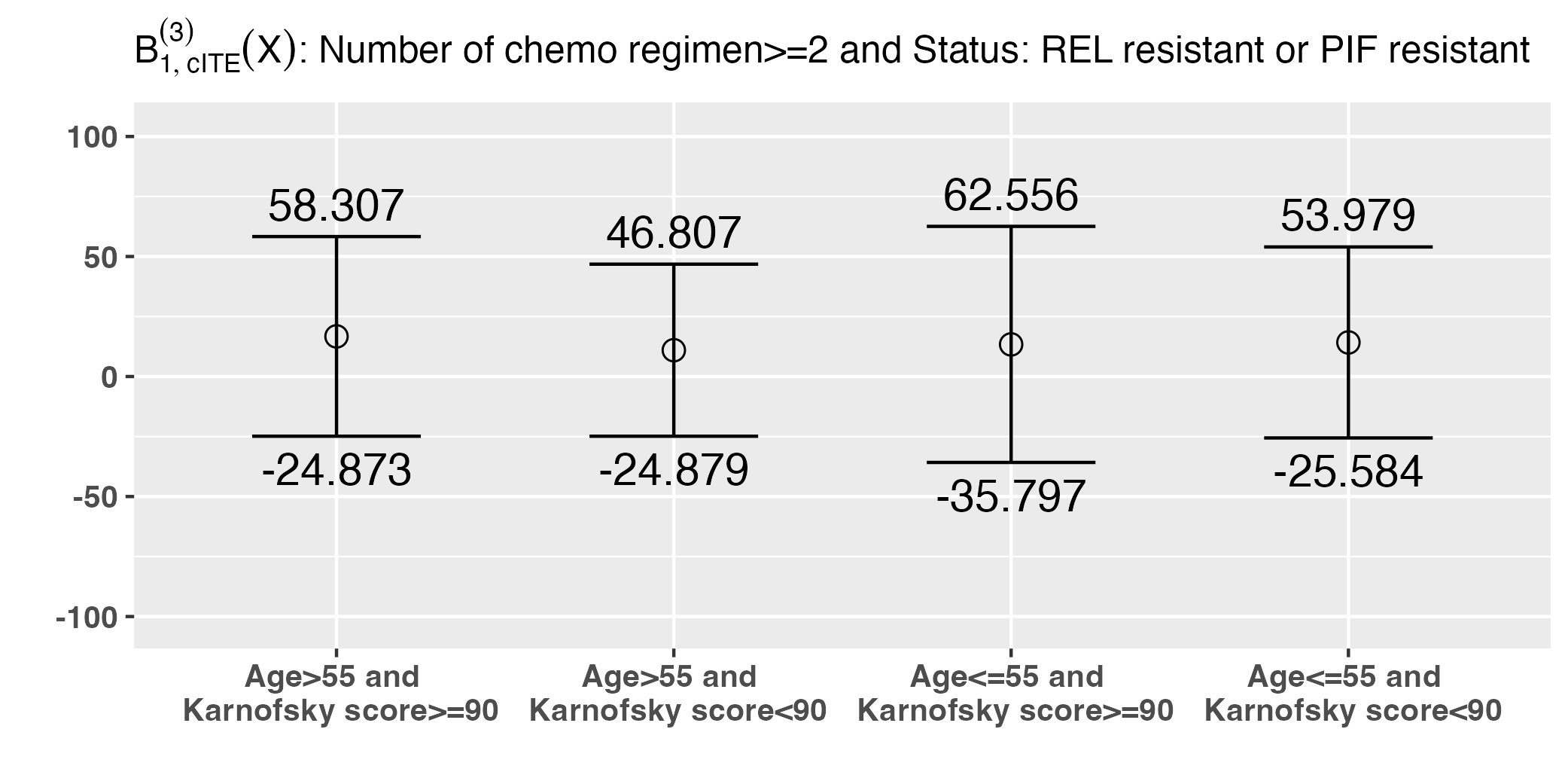}
\end{subfigure}

\end{figure}

\end{document}